\documentclass[a4paper]{elsarticle}

\usepackage{adjustbox}
\usepackage{algorithmic}
\usepackage{algorithm}
\usepackage{array}
\usepackage[cmex10]{amsmath}
\usepackage{amssymb}
\usepackage{booktabs}
\usepackage{caption}
\usepackage{comment}
\usepackage{dsfont}
\usepackage{enumitem}
\usepackage{etoolbox}
\usepackage[official]{eurosym}
\usepackage{geometry}
\usepackage{graphicx}
\usepackage{hyperref}
\usepackage[utf8]{inputenc}
\usepackage{lmodern} 
\usepackage{mathtools}
\usepackage{makecell}
\usepackage{multirow}
\usepackage{nomencl}
\usepackage{pgfplots}
\usepackage{stfloats}
\usepackage{subcaption}
\usepackage{svg}
\usepackage{textcomp} 
\usepackage{tikz}
\usepackage{url}
\usepackage{verbatim}
\usepackage[table,xcdraw,dvipsnames]{xcolor}

\pgfplotsset{width=7cm,compat=newest}

\makenomenclature
\renewcommand\nomgroup[1]{%
  \item[\bfseries
  \ifstrequal{#1}{A}{Sets and Indices}{%
  \ifstrequal{#1}{B}{Decision Variables}{%
  \ifstrequal{#1}{C}{Parameters}{}}}%
]}
\newcommand{\el}{ALK}
\newcommand{\capex}{CAPEX}

\newcommand{\hT}{H_2}
\newcommand{\lcoh}{LCOH}
\newcommand{\ngas}{NG}
\newcommand{\opex}{OPEX}
\newcommand{\p}{P}
\newcommand{\ppa}{PPA}
\newcommand{\smr}{SMR}
\newcommand{\T}{t}
\newcommand{\U}{u}
\newcommand{\y}{y}
\newcommand{\z}{z}

\newcommand{\DO}{D_0}
\newcommand{\Di}{D_1}
\newcommand{\DT}{D_2}

\newcommand{\size}{Cap^{ALK}}
\newcommand{\dt}{\Delta t}
\newcommand{\hdem}{H_2^{dem}}
\newcommand{\lag}{T^{hsb,max}}
\newcommand{\maxfin}{\Dot{m}^{H,in,max}}
\newcommand{\maxfout}{\Dot{m}^{H,out,max}}
\newcommand{\Pmin}{P^{ALK,min}}
\newcommand{\Psb}{P^{sb}}
\newcommand{\thsb}{T^{hsb,min}}
\newcommand{\lagH}{T^{hsb,lag}}
\newcommand{\lagO}{T^{off,lag}}
\newcommand{\boost}[2][]{y^{hsb\_boost}_{\ifx\relax#1\relax\else#1,#2\fi}}

\newcommand{\sizeST}{Cap^{ST}}
\newcommand{\sizeSTmin}{Cap^{ST,min}}

\newcommand{\smrngdes}{q^{ng\_smr\_des}}
\newcommand{\smrngmin}{q^{ng\_smr\_min}}
\newcommand{\sizeSMR}{Cap^{smr}}
\newcommand{\sizeSMRmin}{Cap^{smr,min}}
\newcommand{\smrrr}{R^{smr}} 
\newcommand{\smrsulag}{T^{su}}

\newcommand{\dop}{\delta^{OP}}
\newcommand{\dcold}{\delta^{Cold}}

\newcommand{\cost}{\Lambda}
\newcommand{\elcost}{\Lambda^E_{t}}
\newcommand{\opDegr}{\Lambda^{el,op}}
\newcommand{\coldDegr}{\Lambda^{el,su}}
\newcommand{\gridFee}{\Lambda^{fee,grid}}
\newcommand{\windFee}{\Lambda^{fee,wind}}
\newcommand{\ngCost}{\Lambda^{NG}_{t}}
\newcommand{\ppaCost}{\Lambda^{PPA}}

\newcommand{\rev}{\Pi}
\newcommand{\wth}{\Pi^{H\_wind}}
\newcommand{\gth}{\Pi^{H\_grid}}
\newcommand{\csi}{\xi_{t,u}}

\newcommand{\degr}{degr}
\newcommand{\eff}{\eta^{ALK}}
\newcommand{\effstin}{\eta^{ST,in}}
\newcommand{\effstout}{\eta^{ST,out}}
\newcommand{\hel}{H^{ALK}_{u,t}}
\newcommand{\heltot}{H^{ALK}_{t}}
\newcommand{\hgreen}{H^{green}_{t}}
\newcommand{\hlow}{H^{lowC}_{t}}
\newcommand{\hstin}{H^{in}_{t}}
\newcommand{\hstout}{H^{out}_{t}}
\newcommand{\hsink}[2][]{H^{sink}_{\ifx\relax#1\relax\else#1,#2\fi}}
\newcommand{\hsmr}[1][]{H^{smr}_{\ifx\relax#1\relax\else#1\fi}}

\newcommand{\Pel}{P^{el}_{t,u}}
\newcommand{\Pp}{P^{purch}_{t}}
\newcommand{\Ps}{P^{sold}_{t}}
\newcommand{\Pstack}{P^{s}_{t,u}}
\newcommand{\PW}{P^{W}_{t}}
\newcommand{\Pwth}{P^{wind\_to\_h}_{t,u}}

\newcommand{\smrng}{q^{ng\_smr}_{t}}
\newcommand{\smrqop}{q^{op}_{t}}
\newcommand{\smrqsu}{q^{su}_{t}}
\newcommand{\smrqsb}{q^{sb}_{t}}

\newcommand{\Soff}[1][]{s^{off}_{\ifx\relax#1\relax\else#1\fi}}
\newcommand{\Son}[1][]{s^{on}_{\ifx\relax#1\relax\else#1\fi}}
\newcommand{\Ssb}[1][]{s^{sb}_{\ifx\relax#1\relax\else#1\fi}}
\newcommand{\Ssu}[1][]{s^{su}_{s\ifx\relax#1\relax\else#1\fi}}

\newcommand{\shon}{y^{smr\_sb\_on}_{t}}
\newcommand{\shoff}{y^{smr\_sb\_off}_{t}}
\newcommand{\ssuon}{y^{smr\_su\_on}_{t}}
\newcommand{\sonh}{y^{smr\_on\_sb}_{t}}

\newcommand{\soffsu}{y^{smr\_off\_su}_{t}}

\newcommand{\SOC}[1][]{SOC_{\ifx\relax#1\relax\else#1\fi}}
\newcommand{\ust}{u^{store\_in}}

\newcommand{\yhoff}[2][]{y^{hsb\_off}_{\ifx\relax#1\relax\else#1,#2\fi}}
\newcommand{\yhon}[2][]{y^{hsb\_on}_{\ifx\relax#1\relax\else#1,#2\fi}}
\newcommand{\yoffon}[2][]{y^{off\_on}_{\ifx\relax#1\relax\else#1,#2\fi}}
\newcommand{\yonp}[2][]{y^{on\_psb}_{\ifx\relax#1\relax\else#1,#2\fi}}
\newcommand{\ypon}[2][]{y^{psb\_on}_{\ifx\relax#1\relax\else#1,#2\fi}}
\newcommand{\yph}[2][]{y^{psb\_hsb}_{\ifx\relax#1\relax\else#1,#2\fi}}

\newcommand{\Zoff}[2][]{z^{off}_{\ifx\relax#1\relax\else#1,#2\fi}}
\newcommand{\Zon}[2][]{z^{on}_{\ifx\relax#1\relax\else#1,#2\fi}}
\newcommand{\Zhsb}[2][]{z^{hsb}_{\ifx\relax#1\relax\else#1,#2\fi}}
\newcommand{\Zlag}[2][]{z^{lag\_on}_{\ifx\relax#1\relax\else#1,#2\fi}}
\newcommand{\Zpsb}[2][]{z^{psb}_{\ifx\relax#1\relax\else#1,#2\fi}}

\newcommand{\obj}{
\sum_{t \in T}(\ppaCost + \windFee) \cdot \PW \cdot \dt && \text{(}\ppa \text{ wind cost)} \\
& + \sum_{t \in T} (\elcost + \gridFee) \cdot \Pp \cdot \dt  && \text{(grid electricity cost)} \\
& + \sum_{t \in T} \sum_{u \in U} (\coldDegr \cdot \yoffon[t]{u} + \opDegr \cdot \z_{on,t,u} \cdot \dt) && \text{(}\el \text{ degradation)} \\
& + \sum_{t \in T} (\ngCost \cdot \ngas ) && \text{(} \ngas \text{ use)} \\
& - \sum_{t \in T} \pi_{E,t} \cdot \Ps \cdot \dt && \text{(revenue from electricity sales)}\\
& - \sum_{t \in T} \wth \cdot \hgreen \cdot \dt && \text{(green } \hT \text{ premium)}\\
& - \sum_{t \in T} \gth \cdot \hlow \cdot \dt && \text{(grid } \hT \text{ premium)}\\
}

\newcommand{\ebal}{
\sum_{u \in U} \Pel = \PW + \Pp \quad \forall t \in T
}
\newcommand{\hbal}{
\sum_{u \in U} \hel + \hsmr[t] + \hstout = \hdem + \hstin \quad \forall t \in T
}

\newcommand{\status}{
\Zon[t]{u} + \Zpsb[t]{u} + \Zhsb[t]{u} + \Zoff[t]{u} = 1 \quad \forall t,u \in T, U
}
\newcommand{\onetr}{
\yoffon[t]{u} + \ypon[t]{u} + \yhon[t]{u} + \yonp[t]{u} + \yph[t]{u} + \yhoff[t]{u} \le 1 \quad \forall t, u \in T, U
}

\newcommand{\ontr}{
\Zon[t]{u} = \Zon[t-1]{u} + \yoffon[t]{u} + \ypon[t]{u} + \yhon[t]{u} - \yonp[t]{u}
}
\newcommand{\psbtr}{
\Zpsb[t]{u} = \Zpsb[t-1]{u} + \yonp[t]{u} - \yph[t]{u} - \ypon[t]{u}
}
\newcommand{\hsbtr}{
\Zhsb[t]{u} = \Zhsb[t-1]{u} + \yph[t]{u} - \yhon[t]{u} - \yhoff[t]{u}
}
\newcommand{\offtr}{
\Zoff[t]{u} = \Zoff[t-1]{u} + \yhoff[t]{u} - \yoffon[t]{u}
}

\newcommand{\lageq}{
\sum_{k=t-T_{lag}}^{t} \Zlag[k]{u} \ge T_{lag} \cdot \y_{start,t-t\_lag,u}
}
\newcommand{\hprod}{
\hel = (\DO \cdot \Zon[t]{u} + \Di \cdot \Pstack + \DT \cdot \xi_{t,u}) \cdot (1-\degr_{t,u}) \cdot \dt - \hsink[t]{u}
}
\newcommand{\hcorr}{
\csi \geq (\Pstack)^2
}
\newcommand{\sinkone}{
\hel \le M \cdot (1 - \Zlag[t]{u})
}
\newcommand{\sinktwo}{
\hsink[t]{u} \le M \cdot \Zlag[t]{u}
}
\newcommand{\aggrh}{
\hel = \hgreen + \hlow
}
\newcommand{\green}{
\hgreen \le \eta_t^{ALK} \cdot \Pwth
}
\newcommand{\grid}{
\hlow \le \eta_t^{ALK} \cdot \Pp
}
\newcommand{\restime}{
\thsb \cdot \yhoff[t]{u} \le \sum_{k=t-\thsb}^{t} \Zhsb[k]{u} 
}
\newcommand{\boosting}{
\sum_{step \in Window} \Zhsb[step]{u} \le \thsb + \sum_{step \in Window} \boost[step]{u} 
}
\newcommand{\cons}{
\Pel = \Pstack+ \Psb \cdot \size \cdot (\Zpsb[t]{u} + \boost[t]{u})
}
\newcommand{\stackP}{
\Zon[t]{u} \cdot \Pmin \cdot \size \leq \Pstack \leq \Zon[t]{u} \cdot \size \quad \forall t,u \in T, U
}
\newcommand{\wear}{
{\degr}_{t,u} = {\degr}_{t-1,u} + \dt \cdot \dop \cdot (\Zon[t-1]{u} + \Zpsb[t-1]{u}) + \dcold \cdot \yoffon[t]{u}
}

\newcommand{\opdegrcost}{
\opDegr = \dop \cdot \capex_{stack}/lifetime
}

\newcommand{\sudegrcost}{
\coldDegr = \dcold \cdot \capex_{stack}/lifetime
}

\newcommand{\smrstate}{
\Son[t] + \Ssu[t] + \Ssb[t] + \Soff[t] = 1 \quad \forall t \in T
}
\newcommand{\smrontr}{
\Son[t] = \Son[t-1] + \ssuon + \shon - \sonh 
}
\newcommand{\smrsbtr}{
\Ssb[t] = \Ssb[t-1] + \sonh - \shon - \shoff 
}
\newcommand{\smrsutr}{
\Ssu[t] = \Ssu[t-1] + \soffsu - \ssuon 
}
\newcommand{\smrofftr}{
\Soff[t] = \Soff[t-1] + \shoff - \soffsu 
}

\newcommand{\smrsulength}{
\sum_{k=1}^{\smrsulag} \Ssu[t-k] \ge \smrsulag \cdot \ssuon 
}
\newcommand{\smrload}{
\sizeSMRmin \cdot \Son[t] \le \hsmr[t] \le \sizeSMR \cdot \Son[t] 
}
\newcommand{\rrup}{
\hsmr[t] - \hsmr[t-1] \le \smrrr + \sizeSMRmin \cdot (1 - \Son[t-1])
}
\newcommand{\rrdown}{
\hsmr[t-1] - \hsmr[t] \le \smrrr + \sizeSMR \cdot (1 - \Son[t])
}
\newcommand{\ngcons}{
\smrng = \smrqop + \smrqsu + \smrqsb 
}
\newcommand{\ngconsop}{
\smrqop = (\text{slope} \cdot \hsmr[t]) + (\text{intercept} \cdot \Son[t])
}
\newcommand{\smreff}{
\text{slope} =  \frac{\smrngdes - \smrngmin}{\sizeSMR \cdot (1-\sizeSMRmin)}
}

\newcommand{\strSOC}{
\SOC[t] = \SOC[t-1] + (\hstin \cdot \effstin) - \left(\frac{\hstout}{\effstout}\right) \quad \forall t \in T
}
\newcommand{\strin}{
\hstin \le \maxfin \cdot \ust
}
\newcommand{\strout}{
\hstout \le \maxfout \cdot (1 - \ust)
}
\newcommand{\STlev}{
\sizeST \cdot \sizeSTmin \le \SOC[t] \le \sizeST \quad \forall t \in T
}
\newcommand{\STlevmin}{
\SOC[end] \ge \sizeST \cdot \SOC[0]
}

\begin{document}


\begin{frontmatter}

\title{Green hydrogen integration in refineries: optimizing multi-stack electrolyzer and steam-methane reformer operation under renewable intermittency and market exposure}

\author[tud]{Riccardo Travaglini}
\author[tud]{Dimitrios Xevgenos}
\author[tud]{Kenneth Bruninx}

\address[tud]{Department of Engineering Systems and Services, Delft University of Technology, Jaffalaan 5, Delft, Netherlands}

\begin{abstract}
While Steam Methane Reforming (SMR) remains the dominant production technology in the refining sector, its high carbon intensity necessitates transitional pathways that integrate renewable hydrogen production without compromising supply reliability. However, the decarbonization of hydrogen supply is constrained by process requirements that rarely align with the intermittency of renewable energy. This work presents a techno-economic optimization framework for a hybrid hydrogen production system coupling an existing SMR unit with a grid-connected electrolyzer operating under a wind Power Purchase Agreement and spot market exposure.
The model minimizes total operational hydrogen supply costs under strict demand constraints, allowing for a component-level electrolyzer representation, explicitly modeling multi-stack modularity, variable efficiency, degradation dynamics, and operational state transitions. This enables joint optimization of internal stack scheduling and system-level dispatch, capturing asymmetric module behavior neglected in most of conventional models.
Applied to a refinery case study with an annual demand of about 35 kt of hydrogen, the hybrid configuration reduces both annual operating costs by approximately 45\% compared with the SMR-only baseline (from 1.85 to 1.02 €/kg), and carbon emissions by 25\%. Although stack loads differ over time, optimal scheduling converges to an overall uniform cumulative load distribution across stacks at the end of the optimization horizon, balancing module utilization and limiting asymmetric degradation. Sensitivity analysis identifies hydrogen remuneration schemes as the dominant economic driver, inducing variations in the levelized cost of hydrogen of up to 51\% relative to the reference case, while technical parameters such as module size and and storage capacity exert comparatively limited influence. 
These findings provide a transferable framework for economically viable, brownfield industrial hydrogen decarbonization.
\end{abstract}

\end{frontmatter}

\nomenclature[A]{\(\el\)}{Alkaline electrolyzer technology}
\nomenclature[A]{\(\capex\)}{Capital expenditures}
\nomenclature[A]{\(\hT\)}{Hydrogen}
\nomenclature[A]{\(\lcoh\)}{Levelized cost of Hydroge}
\nomenclature[A]{\(\ngas\)}{Natural Gas}
\nomenclature[A]{\(\opex\)}{Operational Expenditures}
\nomenclature[A]{\(\p\)}{Power}
\nomenclature[A]{\(\ppa\)}{Power purchase agreement}
\nomenclature[A]{\(\smr\)}{Steam methane reformer}
\nomenclature[A]{\(\T\)}{Time step}
\nomenclature[A]{\(\U\)}{Electrolyzer module}

\nomenclature[B]{\(\PW\)}{Wind power [MW]}
\nomenclature[B]{\(\boost\)}{Power boost event to remain in hot standby [-]}
\nomenclature[B]{\(\y\)}{Electrolyzer state transition variable []}
\nomenclature[B]{\(\z\)}{Electrolyzer state variable []}

\nomenclature[B]{\(\degr\)}{Electrolyzer degradation}
\nomenclature[B]{\(\eff\)}{Electrolyzer conversion efficiency}
\nomenclature[B]{\(\effstin\)}{Hydrogen storage charge efficiency}
\nomenclature[B]{\(\hel\)}{Electrolytic hydrogen production of the module $u$}
\nomenclature[B]{\(\heltot\)}{Net electrolytic hydrogen production}
\nomenclature[B]{\(\hgreen\)}{Green electrolytic hydrogen production}
\nomenclature[B]{\(\hlow\)}{Low-carbon electrolytic hydrogen production}
\nomenclature[B]{\(\hstin\)}{Hydrogen input to the storage}
\nomenclature[B]{\(\hstout\)}{Hydrogen output to the storage}
\nomenclature[B]{\(\hsink\)}{Hydrogen lost production during lag times}
\nomenclature[B]{\(\hsmr\)}{$SMR$ hydrogen production}
\nomenclature[B]{\(\Pel\)}{Power input to the electrolyzer}
\nomenclature[B]{\(\Pp\)}{Power purchased from the grid}
\nomenclature[B]{\(\Ps\)}{Power sold to the grid}
\nomenclature[B]{\(\Pstack\)}{Power input to the electrolyzer module}
\nomenclature[B]{\(\Pwth\)}{Wind power input to the electrolyzer}

\nomenclature[B]{\(\smrng\)}{Natural gas input to the $SMR$}
\nomenclature[B]{\(\smrqop\)}{Natural gas input to the $SMR$ during operation}
\nomenclature[B]{\(\smrqsu\)}{Natural gas input to the $SMR$ during startup}
\nomenclature[B]{\(\smrqsb\)}{Natural gas input to the $SMR$ during standby}

\nomenclature[B]{\(\Soff\)}{$SMR$ OFF state}
\nomenclature[B]{\(\Son\)}{$SMR$ ON state}
\nomenclature[B]{\(\Ssb\)}{$SMR$ Standby state}
\nomenclature[B]{\(\Ssu\)}{$SMR$ Startup state}

\nomenclature[B]{\(\shon\)}{$SMR$ Standby-ON state transition}
\nomenclature[B]{\(\shoff\)}{$SMR$ Standby-OFF state transition}
\nomenclature[B]{\(\ssuon\)}{$SMR$ Startup-ON state transition}
\nomenclature[B]{\(\sonh\)}{$SMR$ ON-Standby state transition}
\nomenclature[B]{\(\soffsu\)}{$SMR$ OFF-Startup state transition}

\nomenclature[B]{\(\SOC\)}{Storage state of charge}
\nomenclature[B]{\(\ust\)}{Storage charge/discharge variable}

\nomenclature[B]{\(\yhoff\)}{Electrolyzer hot Standby-OFF state transition}
\nomenclature[B]{\(\yhon\)}{Electrolyzer hot Standby-ON state transition}
\nomenclature[B]{\(\yoffon\)}{Electrolyzer OFF-ON state transition}
\nomenclature[B]{\(\yonp\)}{Electrolyzer ON-pressurized Standby state transition}
\nomenclature[B]{\(\ypon\)}{Electrolyzer pressurized Standby-ON state transition}
\nomenclature[B]{\(\yph\)}{Electrolyzer pressurized-hot Standby state transition}

\nomenclature[B]{\(\Zoff\)}{Electrolyzer OFF state}
\nomenclature[B]{\(\Zon\)}{Electrolyzer On state}
\nomenclature[B]{\(\Zhsb\)}{Electrolyzer hot Standby state}
\nomenclature[B]{\(\Zpsb\)}{Electrolyzer pressurized Standby state}

\nomenclature[C]{\(\size\)}{Electrolyzer installed capacity [MW]}
\nomenclature[C]{\(\dt\)}{Time step size [h]}
\nomenclature[C]{\(\hdem\)}{Hydrogen demand [kg]}
\nomenclature[C]{\(\lag\)}{Time allowed in Hot standby [h]}
\nomenclature[C]{\(\maxfin\)}{Maximum hydrogen storage input [kg]}
\nomenclature[C]{\(\maxfout\)}{Maximum hydrogen storage output [kg]}
\nomenclature[C]{\(\Pmin\)}{Electrolyzer minimum power threshold [MWh]}
\nomenclature[C]{\(\Psb\)}{Electrolyzer standby power consumption [MWh]}
\nomenclature[C]{\(\thsb\)}{Minimum time in hot standby before shutdown [h]}
\nomenclature[C]{\(\lagH\)}{Electrolyzer lag time after warm startup [h]}
\nomenclature[C]{\(\lagO\)}{Electrolyzer lag time after cold startup [h]}
\nomenclature[C]{\(\sizeST\)}{Storage capacity [kg]}
\nomenclature[C]{\(\sizeSTmin\)}{Minimum storage $SOC$ [\%]}
\nomenclature[C]{\(\smrngdes\)}{$SMR$ natural gas design consumption [kg]}
\nomenclature[C]{\(\smrngmin\)}{$SMR$ natural gas minimum consumption [kg]}
\nomenclature[C]{\(\sizeSMR\)}{$SMR$ installed capacity [kg]}
\nomenclature[C]{\(\sizeSMRmin\)}{$SMR$ minimum load threshold [\%]}
\nomenclature[C]{\(\smrrr\)}{$SMR$ ramp rate [\%/h]} 
\nomenclature[C]{\(\smrsulag\)}{$SMR$ lag time after cold startup [h]}

\nomenclature[C]{\(\cost\)}{Cost Parameter [€]}
\nomenclature[C]{\(\elcost\)}{Electricity cost [€/MWh]}
\nomenclature[C]{\(\opDegr\)}{Equivalent operational degradation cost[€]}
\nomenclature[C]{\(\coldDegr\)}{Equivalent startup degradation cost[€]}
\nomenclature[C]{\(\gridFee\)}{Grid transmission fees[€]}
\nomenclature[C]{\(\windFee\)}{Wind power transmission fees[€]}
\nomenclature[C]{\(\ngCost\)}{Natural gas cost [€/kg]}
\nomenclature[C]{\(\ppaCost\)}{PPA cost [€/MWh]}

\nomenclature[C]{\(\rev\)}{Revenue parameter [€]}
\nomenclature[C]{\(\wth\)}{Green hydrogen premia [€/kg]}
\nomenclature[C]{\(\gth\)}{Low carbon premia [€/kg]}

\nomenclature[C]{\(\dop\)}{Operational degradation }
\nomenclature[C]{\(\dcold\)}{Startup degradation}


\section{Introduction} \label{sec:intro}
Grey hydrogen currently dominates global hydrogen supply. Replacing it with green alternatives represents one of the most direct steps towards a climate-neutral industry. The refining sector represents a major source of hydrogen-related emissions and a prime candidate for near-term decarbonization through the partial substitution of fossil-based hydrogen. Currently, hydrogen production in refineries is, in fact, dominated by Steam Methane Reforming (SMR), a mature technology that is reliable but highly carbon-intensive \cite{katebah_analysis_2022, howarth_how_2021}.

The refining sector uses fossil fuel-based hydrogen primarily for hydrotreating processes, such as sulfur removal, and hydrocracking to upgrade heavier oil fractions into lighter products, essential for the production of transport fuels \cite{irena_green_2022, iea_global_2025}. These processes impose stringent operational constraints, including the need for a continuous, high-purity hydrogen supply to ensure process stability and safety \cite{iea_global_2025, gothel_evaluating_2025}. This requires a base-load supply that rarely aligns with the intermittency of Variable Renewable Energy (VRE).

The transition from the conventional hydrogen production pathways in industrial contexts is far from trivial. Its economic viability remains highly sensitive to electricity prices, electrolyzer utilization rates, and market exposure \cite{irena_green_2020, dnv_hydrogen_2022}. Power Purchase Agreements (PPA) for renewable electricity for grid-connected electrolyzers can reduce both carbon footprint and market exposure, access to the electricity grid can increase electrolyzer utilization factors, reducing hydrogen production costs and guaranteeing the demand satisfaction \cite{north_sea_wind_power_hub_offshore_2025, sayed-ahmed_strategies_2025, matute_techno-economic_2023, mughal_energy-economic-environment_2025}.  

A critical review of the state-of-the-art reveals two distinct gaps in the literature regarding the operational integration of electrolyzers into existing industrial facilities. 

First, many studies conceptualize electrolytic hydrogen production as a greenfield investment \cite{shin_techno-economic_2023, ibanez-rioja_off-grid_2023, al-mahmodi_sensitivity-based_2025, lux_role_2022, travaglini_offshore_2025}. Only a limited number of studies have examined the integration of electrolysis into existing industrial sites where an SMR unit is already operational. In most literature, the SMR is often assumed to be phased out or replaced entirely by the electrolysis facility \cite{al-qahtani_uncovering_2021, moradpoor_green_2023} or electrolyzer is modeled as a passive load that absorbs surplus renewable energy or produces more hydrogen \cite{katebah_analysis_2022, travaglini_towards_2024} without considering the strict obligation to meet a constant industrial demand. This overlooks the role of transitional hybrid configurations in industrial decarbonization, where SMR units operate alongside electrolyzers producing green hydrogen to meet specific environmental targets. In this context, the SMR acts as a physical hedge against low renewable availability or high electricity prices, ensuring a continuous hydrogen supply to downstream processes \cite{martinez_alonso_phasing_2024}. From an industrial perspective, this transitional configuration represents an economic necessity rather than a technical compromise. At refinery scale, hydrogen scheduling faces specific challenges: (i) a large and nearly constant demand must be met at every hour with high purity; (ii) the SMR has a high minimum load and limited ramp rates, so it cannot simply follow the residual demand left by the electrolyzer; (iii) electricity and natural gas procurement are coupled, so the economic optimum depends on PPA terms, spot prices, and hydrogen certification rules. Modeling the coordinated operation of electrolyzers and SMRs under realistic energy market conditions is, therefore, key to assessing the viability of hybrid decarbonization pathways.

Second, many studies rely on simplified representations of process units. Electrolyzers are frequently modeled using fixed efficiencies \cite{matute_multi-state_2021, martinez_alonso_phasing_2024} or linearized operational curves \cite{varela_modeling_2021, pavic_pvbattery-hydrogen_2022}, both inadequate to mimic the electrolyzer behavior when coupled with an intermittent power input \cite{baumhof_optimization_2023}. Such lumped-parameter models describe the whole plant as a single equivalent unit, with one efficiency curve, one operating state, and one degradation rate. As a result, the minimum load is applied to the total installed capacity rather than to individual stacks, which artificially narrows the operating range of a modular plant. Stacks cannot be switched off or kept in standby (SB) individually, and degradation, when considered, is described by a single plant-level rate, often independent of how the plant is operated. Finally, the standard practice in energy system modeling implicitly assumes uniform or single-stack operation, neglecting the internal configuration of green hydrogen production systems. These systems are expected to consist of multiple modules, each made up of one or more electrolyzer stacks. The way power is distributed among multiple stacks, however, affects the utilization of the available energy and leads to different degradation pathways and rates at the module level, making stack scheduling a relevant factor for accurate performance and lifetime assessment. Consequently, there remains a limited understanding of how component-level performance dynamics, including degradation and variable efficiency, influence optimal operational strategies and costs.

Recent work has begun to address some of these limitations by considering electricity portfolio optimization and hybrid hydrogen production systems. Brucksch et al. \cite{brucksch_evaluating_2025}, for example, develop a stochastic mixed-integer linear programming model to optimize renewable electricity portfolios for green hydrogen production under price and demand uncertainty. Their analysis highlights the importance of PPA portfolio design, battery storage, and regulatory temporal matching rules in determining hydrogen production costs. Similarly, Martinez Alonso et al. \cite{martinez_alonso_phasing_2024} analyse the gradual integration of electrolysis into ammonia production systems traditionally based on $\smr$. Their optimal dispatch model captures the coexistence of production pathways and evaluates how carbon pricing, electricity prices, and renewable contracts affect the economic feasibility of replacing $\smr$. Although these studies move toward a more integrated perspective, they still rely on modelling simplifications (e.g., constant electrolyzer efficiency). Hydrogen demand is often represented as flexible or entirely supplied by electrolysis, and the operational interaction between electrolyzers and existing $\smr$ units is typically simplified. Consequently, explicit dispatch coordination between multiple hydrogen production technologies under realistic industrial demand constraints remains limited in the literature.

On the other hand, a few studies have sought to improve the level of technical detail used to represent electrolyzer operation within optimization frameworks. Matute et al. \cite{matute_multi-state_2021} introduce a techno-economic dispatch model that distinguishes multiple operational states, including production, hot standby (HSB), and idle, showing that explicitly modelling these states can reduce estimated hydrogen production costs. Pavlic et al. \cite{pavic_pvbattery-hydrogen_2022} analyse the participation of hydrogen systems in multiple electricity and balancing markets within an integrated renewable power plant framework, enabling long-term profitability assessment. Varela et al. \cite{varela_modeling_2021} develop a mixed-integer linear programming model for scheduling alkaline electrolyzers that incorporates operational states, transitions, ramp rates, and start-up constraints. These contributions demonstrate increasing sophistication in representing operational flexibility and market participation. However, important aspects of electrolyzer behavior remain simplified. Efficiency is typically linearised, degradation effects are rarely modelled explicitly, electrolyzers are usually represented at the plant level rather than as modular assemblies of independently operated stacks, and SB states are usually not distinguished. Consequently, internal scheduling decisions, uneven stack utilization, and degradation-driven operational trade-offs are generally not captured. This limits the ability of current optimization models to reflect the operational realities of large industrial electrolyzer plants.

A further line of research addresses power allocation among multiple electrolyzers and the resulting non-uniform degradation. Zheng et al. \cite{zheng_off-grid_2023} propose a power allocation strategy for multi-electrolyzer systems that accounts for both variable efficiency and degradation. Wang et al. \cite{wang_optimization_2024} develop a control strategy for multi-electrolyzer systems that respects the minimum load of each unit, improving renewable energy utilization and electrolyzer lifespan. Zhou et al. \cite{zhou_cluster_2025} include temperature, gas impurities, and hot and cold starts in a predictive degradation model to reduce the degradation discrepancy among electrolyzers. These studies show that the allocation of power among stacks matters for plant lifetime. However, they consider stand-alone renewable-powered plants and rule-based or plant-internal allocation for different electrolyzers, without a fixed industrial demand, a backup production technology, or exposure to electricity and hydrogen markets. Whether degradation-balancing allocation emerges, and at what cost, when stack scheduling is embedded in the cost-optimal dispatch of a hybrid SMR–electrolyzer system has not been investigated.

Table \ref{tab:literature} summarizes the key features of the relevant sources, comparing them with the present study. 

\begin{table}[h]\centering\small
\caption{Electrolyzer representation in multi-state scheduling models.}
\label{tab:literature}
\begin{tabular}{lllll}
\toprule
Study & States & Level & Efficiency & Degradation \\
\midrule
Matute \cite{matute_multi-state_2021}  & On, HSB, Off & Plant & Constant & Operation \\
Varela \cite{varela_modeling_2021}     & On, SB, Off & Unit & Linearized & -- \\
Raheli \cite{raheli_conic_2023}        & On, SB, Off & Plant & Second order & -- \\
Baumhof \cite{baumhof_optimization_2023}  & On, SB, Off & Plant & Piecewise linear & -- \\
Zheng \cite{zheng_off-grid_2023}       & On, HSB, Off & Unit & Second order & Start-up \\
Wang \cite{wang_optimization_2024}     & On, HSB, Off & Unit & Second order & -- \\
Zhou \cite{zhou_cluster_2025}          & On, HSB, Off & Unit & Variable & Operation, Start-ups \\
This work                              & On, PSB, HSB, Off & Stack & Second order & Operation, Start-ups \\

\bottomrule
\end{tabular}

\vspace{2pt}
{\footnotesize SB: standby; HSB: hot standby; PSB: pressurized standby. Unit: independently dispatched electrolyzers. Plant: single electrolyzer.}
\end{table}

\paragraph{Contribution and Novelty}



To address these gaps, this paper investigates the integration of electrolysis into an existing industrial refinery operating alongside a conventional SMR, where hydrogen is a chemical feedstock subject to strict demand-side constraints. While the coexistence of SMR and electrolysis has been partially addressed in previous studies \cite{moradpoor_green_2023, martinez_alonso_phasing_2024}, the merit of this work lies in combining such a brownfield configuration with a component-level, multi-state electrolyzer model and with multiple market rules, namely a wind PPA, spot market exposure, and remuneration schemes for certified renewable and low-carbon hydrogen. The proposed model optimizes the dispatch of a hybrid system including a green hydrogen plant and an existing SMR unit. The objective is to minimize the total cost of hydrogen supply while ensuring uninterrupted delivery to refinery processes.

Compared with existing multi-electrolyzer allocation studies \cite{zheng_off-grid_2023, wang_optimization_2024, zhou_cluster_2025}, the green electrolysis plant is modeled as a multi-stack system, explicitly representing the number and capacity of individual modules and optimizing their scheduling over time. Unlike previous multi-state formulations, which apply the operating-state logic at plant level \cite{matute_multi-state_2021, varela_modeling_2021}, each sub-stack has its own state, with independent transitions and module-specific degradation tracking. The states include production, pressurized and hot standby states, and offline, together with transition constraints and time lags for each transition. Pressurized standby reflects the operation of industrial pressurized alkaline systems, where keeping the stack under pressure avoids the time and energy required for depressurization and subsequent restart \cite{baumhof_optimization_2023}.

This level of detail is required because multi-stack dispatch is not equivalent to generic multi-unit scheduling. Stacks are dispatched within the same power envelope, but each operates at its own load point and degrades at its own rate. The allocation of power among stacks, therefore, determines both the part-load efficiency of the plant and the distribution of degradation across modules, with direct consequences on hydrogen output over the project lifetime. Plant-level models cannot represent these trade-offs, and thus cannot assess whether cost-optimal dispatch leads to uneven ageing of the modules.

By explicitly modeling the operational interplay between renewable electricity, market exposure, and existing hydrogen infrastructure, this work provides a framework for the gradual decarbonization of the hydrogen supply of the refining sector that can be transferred to other brownfield sites with continuous hydrogen demand.

The remainder of this paper is structured as follows. The methodological framework and mathematical formulation in Section \ref{sec:Methods} are followed by the case study description in Section \ref{sec:Case study}. Finally, Section \ref{sec:Results} discusses the main results and sensitivity analyses, followed by the conclusions.

\section{Methods}\label{sec:Methods}
First, a description of the hydrogen production plant is provided. Second, the scheduling optimization problem is outlined, detailing the equations and constraints used to mimic the behavior of components, such as the electrolyzer modules, the $\smr$, and the hydrogen storage system. Last, the KPIs used to evaluate the obtained schedules are detailed.

\subsection{Hydrogen production plant}
\begin{figure}[!ht]
    \centering
    \includegraphics[width=1\textwidth]{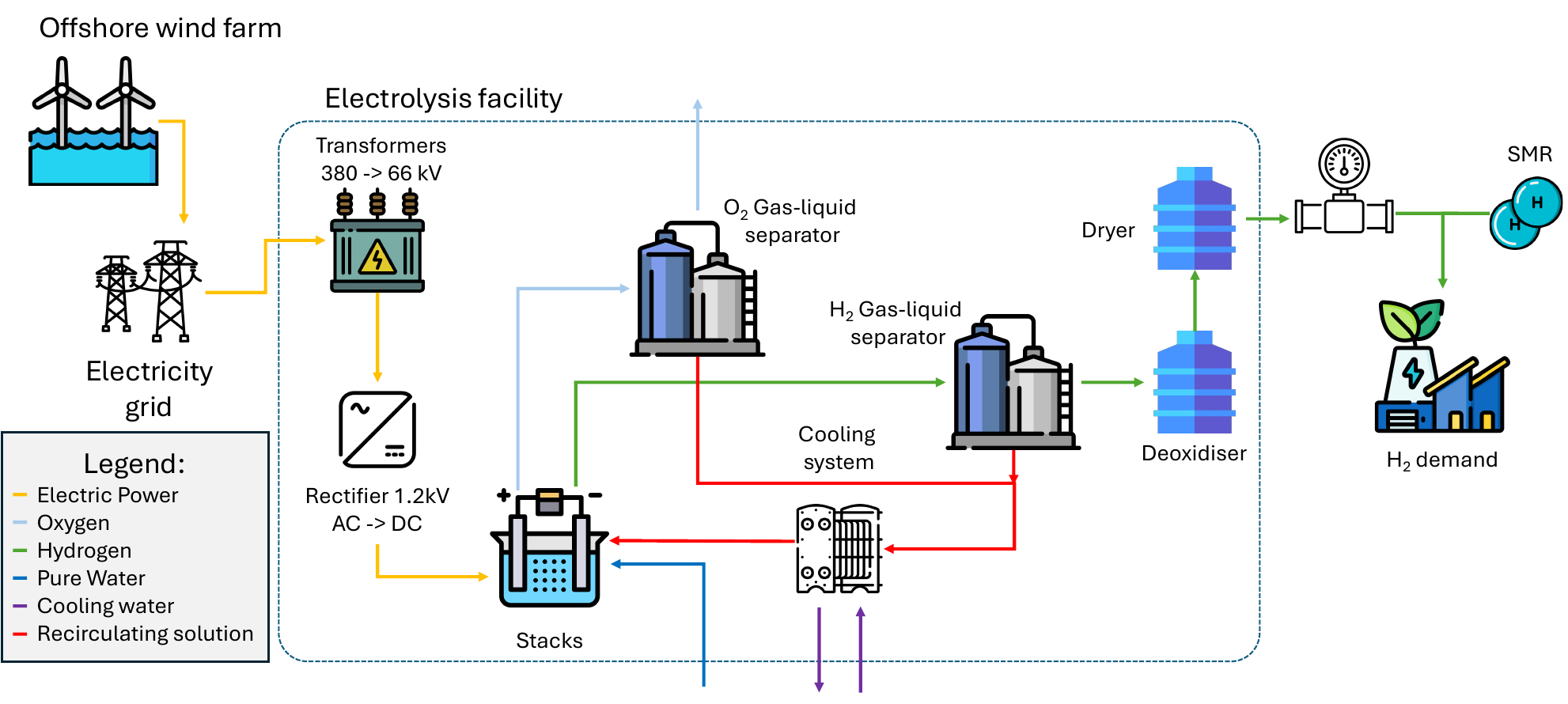}
    \caption{Conceptual representation of the hydrogen supply chain, including the energy and material flows that constitute the system interfaces. Electricity is supplied from the grid to the plant and is distributed to the electrolyzer modules, which produce hydrogen and oxygen. The hydrogen flow is processed downstream, including gas-liquid separation, deoxidization, and drying, and then delivered to the demand or storage system. The oxygen is routed through gas–liquid separators, where entrained electrolyte is recovered and returned to the electrolyzer circuit. Excess heat is removed by a dedicated cooling system, ensuring the recirculating electrolyte temperature remains within allowable limits.}
    \label{fig:plant scheme}
\end{figure}

The numerical framework proposed mimics the behavior of a hybrid hydrogen supply system for an industrial refinery with a constant, inelastic hydrogen demand, reflecting the hydrogen needed for hydrotreating and hydrocracking processes (Fig.\ref{fig:plant scheme}). The primary operational goal is to reliably and continuously satisfy the fixed demand by optimally dispatching the available $\hT$ production assets. This minimization is not purely based on direct operational expenses but is also influenced by a premium-based incentive structure tied to the source of $\hT$ generation. This scheme reflects the potential green premia the refinery owner collects on downstream products.

Hydrogen supply is ensured by two production technologies. The first is an existing $\smr$ with a nominal production capacity equal to the refinery’s hydrogen demand. The $\smr$ represents the conventional fossil-based hydrogen production pathway and operates using natural gas as feedstock. 
The second production unit is an alkaline electrolyzer ($\el$), a low-carbon hydrogen alternative within the refinery system. The electrolyzers convert electricity and water into hydrogen and provide operational flexibility. Two electricity procurement options are considered: (i) electricity supplied through a virtual $\ppa$ at a predetermined contractual price, and (ii) electricity purchased directly from the grid at time-dependent market prices. This generally results in higher electrolyzer capacity factors, ensuring the green character of the produced hydrogen, and improved electrolytic hydrogen integration in industrial contexts \cite{moradpoor_green_2023}. Finally, electricity supplied under a $\ppa$ is contractually but not physically dedicated to the electrolyzer. Therefore, depending on the market conditions, the refinery operator is free to either use, sell, or curtail the wind power.
 
The plant includes a hydrogen storage facility, enabling temporal decoupling between hydrogen production and demand. This allows storing $\hT$ produced during peak wind generation periods or when electricity market conditions are favorable and withdrawing hydrogen when production is insufficient or economically disadvantageous. 

\subsection{Numerical modelling}
The presented model builds upon the framework presented by Raheli et al. \cite{raheli_conic_2023}, which is adopted to mimic the stack behavior. The resulting formulation is expressed as a Mixed-Integer Linear Programming (MILP) or Mixed-Integer Second-Order Cone problem (see below) aimed at minimizing the total $\opex$ over a specified time horizon while meeting a fixed hydrogen demand. The formulation accounts for energy and natural gas ($\ngas$) expenditures, electrolyzer operation, and revenue from energy sales, using Gurobi as the numerical solver.

To manage the computational complexity associated with long-term operational scheduling with hourly resolution, a rolling horizon approach is adopted, using ten days and one week as the optimization window and step. The window configuration was selected based on the characteristic time scales of the system. The weekly step captures the weekly patterns of electricity prices and wind generation, while the three-day look-ahead exceeds the time scales of the decisions coupling consecutive days: the hydrogen storage is sized to buffer intra-day fluctuations, and the transition times between electrolyzer operating states are in the order of hours. Moreover, since the model assumes perfect foresight of prices, wind availability, and demand, the look-ahead period is not affected by forecast errors, and extending it would provide information on future conditions that has little influence on the implemented decisions. To ensure temporal consistency between consecutive optimization windows, selected variables are transferred as linking variables. Specifically, the final state of charge ($\SOC$) of the storage system, operational states of electrolyzer and $\smr$, and accumulated electrolyzer degradation at the end of each implemented week are imposed as initial conditions for the subsequent window.

\subsubsection{Objective function}
Total $\opex$ is calculated at each time step by accounting for energy procurement costs, electrolyzer degradation, and potential revenue streams. Electricity for the electrolyzer can be supplied by the $\ppa$ or the electricity grid. While wind electricity consumption ($\PW$) is priced according to a fixed contractual value $\ppaCost$, electricity purchased from the grid ($\Pp$) is valued at the wholesale market price $\elcost$. Both energy sources are subject to volumetric network charges for use of the transmission infrastructure ($\windFee$ and $\gridFee$). Natural gas consumption for hydrogen production through the $\smr$ is valued at the natural gas price $\ngCost$.  Electrolyzer operation is associated with degradation-related costs that reflect the progressive aging of the stacks. This is modeled using equivalent costs per operating hour ($\opDegr$) and per startup event ($\coldDegr$), capturing the impacts of continuous operation and thermal cycling on stack lifetime.

In addition to operational costs, the framework also accounts for revenue streams. When economically advantageous, surplus wind electricity can be sold ($\Ps$) to the electricity market at the prevailing spot price. Electrolytic hydrogen production benefits from a premium scheme that rewards hydrogen generated using renewable electricity ($\wth$) or low-carbon electricity ($\gth$) sources, thereby providing an economic incentive to prioritize electrolyzer operation over $\smr$-based production depending on the energy vector employed.
 
The resulting objective function can be summarized as:

\begin{equation}
\begin{aligned}
\min Z = & \obj
\end{aligned}
\end{equation}

where $P$ represents a power flow, $\rev$ a revenue and $\cost$ a cost, the subscript $\T$ refers to the time step, $\dt$ represents the length of a time step, $\z$ and $\y$ the electrolyzer operations state and state transition (see below), and the subscript $\U$ refers to the electrolyzer module.  

Marginal costs of operational and startup degradation are estimated using an approach akin to that proposed for battery marginal cycle aging in \cite{xu_factoring_2018}, by extrapolating the equivalent cost for stack degradation. Specifically, the aforementioned costs are calculated as follows:

\begin{align}
&   \opdegrcost \\
&   \sudegrcost
\end{align}

where  $\dop$ or $\dcold$ represent the operational or startup degradation. In what follows, the constraints that apply to this scheduling problem are detailed. 

\subsubsection{Electricity and hydrogen balance}
At each time step, the power consumed by the electrolyzer modules is sourced either from available wind energy or the grid:

\begin{equation}
\ebal
\end{equation}

Assuming a rigid demand, the model must satisfy a minimum hydrogen delivery target ($\hdem$) at every time step, combining the outputs of both production technologies. Excess $\hT$ can be stored ($\hstin$) and used ($\hstout$) in later periods: 

\begin{equation}
\hbal
\end{equation}

\subsubsection{Electrolyzer modules}
The model by Raheli et al. \cite{raheli_conic_2023} has been modified to include a distinction between standby states, lag time during state transitions, the impact of degradation mechanisms, a differentiation between electrolyzer energy sources, and interactions with auxiliary systems. 

\paragraph{Electrolyzer State Logic}
The electrolyzer's operational flexibility is modeled using a discrete state-space approach. Besides the \textit{On} and \textit{Off} states, each electrolyzer unit $\U$ can experience at each time step $\T$ a hot or a pressurized standby. This last operational state has been introduced in this study, allowing the electrolyzer to remain pressurized while not producing hydrogen. This enables faster restarts while avoiding energy-intensive repressurization, which would otherwise accelerate component degradation.

\begin{figure}[!ht]
    \centering
    \includegraphics[width=0.8\textwidth]{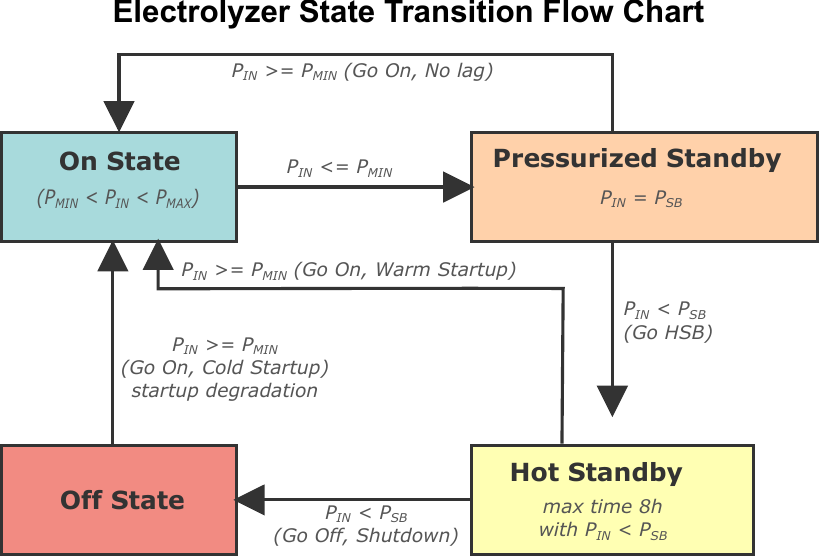}
    \caption{Electrolyzer state diagram, illustrating the allowed transitions, the conditions triggering them, and the associated degradation incurred.}
    \label{fig:state_diagram}
\end{figure}

The operating states (Fig. \ref{fig:state_diagram}) can be summarized as follows:
\begin{itemize}
    \item \textbf{On ($\Zon{}$):} The module is active and producing hydrogen. The component's conversion efficiency depends on the power input. This state is associated with a time degradation that simultaneously reduces the component's conversion efficiency and remaining lifetime. 
    \item \textbf{Pressurized Standby ($\Zpsb{}$):} The module does not produce hydrogen, but the pressure and temperature levels are kept as in the last ON state, simulating an idle phase. This is allowed by the thermal inertia of the stacks and gas-liquid separators. A minor amount of energy is needed to maintain the system pressurized, and the time degradation takes place.
    \item \textbf{Hot Standby ($\Zhsb{}$):} The component keeps its temperature due to the high thermal inertia of its sub-components, but pressure decreases. This represents a hot state that requires active thermal management to maintain the temperature of the stacks. Resuming hydrogen production requires repressurizing the system,  resulting in a lag time in which electricity is consumed without any hydrogen production.
    \item \textbf{Off ($\Zoff{}$):} The module is completely shut down. Restarting hydrogen production requires bringing the temperature of the system to operating levels and pressurizing. This results in a high degradation rate for each start-up due to the mechanical stress induced in the stacks.
\end{itemize}

To ensure that each unit is in exactly one state per time step, a binary status constraint is enforced:

\begin{equation}
\status
\end{equation}

Note that this constraint applies to each module individually, increasing the system's flexibility. Status transitions are captured by the transition variable $\y_{i,t,u}$, where the subscript i represents the specific state shift. In each time step, only one state transition is allowed:

\begin{equation}
\onetr
\end{equation}

As shown in figure \ref{fig:state_diagram}, besides power availability, state transitions result from the cost minimization. These transitions define the time in which the stacks remain in the on, off, and standby states.
First, the on state is defined as:

\begin{equation}
\ontr
\end{equation}

Specifically, in the allowed standby sequence, the unit typically moves from On to Pressurized Standby ($\yonp{}$), then to Hot Standby ($\yph{}$) if the standby power ($\Psb$) is not provided, and finally to Off ($\yhoff{}$) if the $\Psb$ is not provided after the thermal decay time. While the On state allows for just the $\yonp{}$ transition when the minimum power threshold ($\Pmin$) is not met, the stand-by statuses are slightly more complex. Two possible warm startups are allowed, depending on the standby state:

\begin{align}
\psbtr \\
\hsbtr
\end{align}

While the component can be turned on from the pressurized standby state ($\ypon{}$) with no lag time if the minimum threshold is met, a lag time is needed for the transition from the hot state ($\yhon{}$). On the other hand, moving from Off to On ($\yoffon{}$) is allowed with a cold start event, but it results in the highest degradation and energy penalties due to a long time where power is consumed without producing hydrogen:

\begin{equation}
\offtr
\end{equation}

This represents the only other case where degradation is considered in addition to the operational wear.  

\paragraph{Hydrogen Production}
The hydrogen production is modeled using a Second-Order Cone ($\SOC$) approximation to capture the non-linear efficiency curve of the stack\cite{raheli_conic_2023}. If the minimum power threshold is met, the electricity input is converted into hydrogen as follows:

\begin{align}
& \hprod \label{eq: hprod}\\
& \hcorr
\end{align}

The total hydrogen produced $\hel$ is a function of the theoretical production, corrected to take into account the cumulative degradation ($\degr$), a numerical parameter calculated at each time step, minus a sink variable. The theoretical production follows a quadratic relationship with the module power $\Pstack$ where $\DO$, $\Di,$ and $\DT$ represent empirical curve-fitting coefficients, set as -32.9, 21.9, and -0.04. The variable $\csi$ is an auxiliary variable used to linearize the quadratic term into a conic constraint as extensively described in \cite{raheli_conic_2023}. This ensures that the model accounts for the diminishing returns of efficiency at high power densities. The $\hsink[]{}$ term is a modeling fix that reproduces the power consumption by the modules without producing hydrogen after warm and cold startups. To ensure the model accurately reflects zero gas output during these periods despite the unit consuming power, the following constraints are applied:

\begin{align}
    \lageq \\
    \sinkone \\
    \sinktwo
\end{align}

The binary variable $\Zlag{}$ is triggered when a transition to the On state occurs from either Off or Hot Standby. The duration of this lag is dictated by parameters $\lagH$ and $\lagO$. $M$ is a sufficiently large constant. When $\Zlag{}=1$, the hydrogen production $\hel$ is forced to zero. 

A distinction between electrolytic green and low-carbon hydrogen based on the maximum production, depending on the two different sources of electricity, has been included as follows:

\begin{align}
    \aggrh \\
    \green \\
    \grid 
\end{align}


\paragraph{Electricity consumption}
The module and the balance-of-plant electricity consumption are modeled as:

\begin{equation}
    \cons
\end{equation}

The total power $\Pel$ drawn by unit $\U$ consists of two primary components. The first is the variable module power $\Pstack$, which is only non-zero when the unit is in the On state:

\begin{equation}
    \stackP
\end{equation}

The second component represents the constant auxiliary power $\Psb$ required to maintain pressure while in Pressurized Standby or to provide thermal energy during a boost event. This ensures that the optimizer accounts for the energy cost of keeping the electrolyzer "warm" for faster response times.

\paragraph{Thermal management}
Hot Standby is a temporary state in which the unit remains warm, enabling a faster restart than from the \textit{OFF} state. To capture the thermal inertia of the module, the unit remains in $\Zhsb{}$ for a minimum duration ($\thsb$) before the transition to Off is allowed:

\begin{equation}
    \restime
\end{equation}

However, within this transient, the model allows for both a reactivation of the module with a $\yhon{}$ transition or to stay in $\Zhsb{}$ beyond its natural thermal decay limit by applying a "boost" ($\boost{}$), which leads to additional electricity consumption.

\begin{equation}
    \boosting
\end{equation}

This sliding window constraint ensures that if the sum of $\Zhsb{}$ states exceeds the thermal limit ($\thsb$), at least one boost action must have been performed within that same window to justify the continued stay in the warm state.

\paragraph{Degradation constraints}
To estimate the remaining lifetime of the electrolyzer, the model tracks its cumulative wear due to both operation and cold startups. Degradation is estimated as follows:

\begin{equation}
    \wear
\end{equation}

Degradation ($\degr$) occurs through two mechanisms: a fixed rate $\dop$ during active operation ($\Zon{}$) and pressurized standby ($\Zpsb{}$) and a discrete penalty $\dcold$ every time a cold start ($\yoffon{}$) occurs. 

Degradation is treated as an equivalent cost and as a reduction in conversion efficiency, while no hard end-of-life constraint is imposed. This choice does not affect the optimal schedules in this study. No stack reaches its end of life within the considered horizon of one year, given the yearly degradation is one order of magnitude lower than the replacement threshold, so a hard constraint would never become active. 

\subsubsection{Steam Methane Reformer}
The $\smr$ unit is a hydrogen production asset with limited operational flexibility due to its high operating temperature and thermal inertia. This induces limited ramp rates, long startup times, and a high minimum load requirement. The $\smr$ consumes natural gas and fuel gas to supply both the chemical feedstock and the thermal energy required for the endothermic reforming reactions.  

\paragraph{State Definition and Transition Logic}
At any time $\T$, the unit must occupy exactly one of four mutually exclusive states: On ($\Son{}$), Startup ($\Ssu{}$), Standby ($\Ssb{}$), or Off ($\Soff{}$). Only one state is active per time step:

\begin{equation}
    \smrstate
\end{equation}

Similar to the electrolyzer block, the transitions between these states are modeled using binary variables that specify the allowed transitions. First, the On state evolves based on successful startups $\ssuon$ and transitions from $\shon$ or to standby $\sonh{}$:

\begin{equation}
    \smrontr
\end{equation}

From "ON", the component can move to standby ($\sonh{}$) and to "OFF" ($\shoff$) if the required energy ($\smrqsb$) is not provided:

\begin{align}
&   \smrsbtr \\
&   \smrofftr
\end{align}

Finally, the cold start-up of the component is reproduced by:

\begin{equation}
    \smrsutr
\end{equation}

However, the $\smr$ requires a fixed time period $\smrsulag$ to reach operational temperature. The model enforces that a transition to the "On" state can only occur if the startup sequence was initiated exactly $\smrsulag$ steps prior and remained active throughout the window:

\begin{equation}
    \smrsulength
\end{equation}

\paragraph{Operational and ramp limits}
The $\smr$ operates within a specific operating window to maintain catalyst health and thermal stability. In the On-state ($\Son{} = 1$), hydrogen production ($\hsmr$) is constrained by a minimum stable load and the maximum nominal capacity:

\begin{equation}
    \smrload
\end{equation}

To prevent thermal stress, the change in hydrogen production between consecutive time steps is restricted by a ramp rate ($\smrrr$), corrected for the minimum operating point ($\sizeSMRmin$) during start-up and shutdown:

\begin{align}
&    \rrup \\
&    \rrdown
\end{align}
    

\paragraph{Natural gas consumption}
The fuel consumption $\smrng$ is modeled using a linear approach that accounts for variable efficiency during operation and fixed fuel requirements during startup and standby.

\begin{align}
&    \ngcons \\
&    \ngconsop \\
&    \smreff
\end{align}

The fuel consumption during production is calculated via a linear interpolation (slope-intercept) based on full-load and min-load efficiency points. The $\smr$ consumes a fixed percentage of its nominal input to increase the temperature during the startup sequence $\smrqsu$ or to maintain it while in a hot standby state $\smrqsb$. 

Part-load efficiency losses are captured by the load-dependent fuel consumption (Eq.~35), and the fuel required during start-up and standby by $q^{su}_t$ and $q^{sb}_t$. Additional fuel consumption during load changes is neglected: since ramps are limited to 10\%/h, the reformer is assumed to move through a sequence of quasi-steady operating points. Similarly, equipment aging induced by SMR start-ups and shutdowns, such as thermal cycling of reformer tubes, is not modeled. This assumption does not affect the results of this study, since the SMR never shuts down in any of the analyzed scenarios (Section \ref{sec:results_scheduling}), but it would lead to an overestimation of SMR flexibility in configurations with frequent cycling.

\subsubsection{Hydrogen storage}

\paragraph{State of Charge Balance}
The core of the storage model is the mass balance equation, which tracks the quantity of hydrogen stored ($\SOC$) across the time horizon.

\begin{equation}
    \strSOC
\end{equation}

Where $\SOC[t]$ represents the state of charge of the storage, namely the mass of hydrogen currently in the tank at the end of time step $\T$. This is calculated by adding to the storage level from the previous step ($\SOC[t-1]$) the mass of hydrogen flowing into storage $H_{in,t}$, adjusted by the charging efficiency $\effstin$ that accounts for compression losses, and subtracting the mass of hydrogen extracted from storage $\hstout$.

\paragraph{Flow rate and operational limits}
A binary variable $u_{store\_in}$ is used to prevent simultaneous charging and discharging:

\begin{align}
    \strin \\
    \strout
\end{align}

The storage level is strictly bounded between a minimum safety level $\sizeSTmin$ and the maximum physical capacity:

\begin{equation}
    \STlev
\end{equation}

To ensure the optimization does not "empty" the tank at the end of the optimization horizon, a cyclic constraint on the SOC is considered:

\begin{equation}
    \STlevmin
\end{equation}


\subsection{Key Performance Indicators}

\subsubsection{LCOH} \label{sec:Methods_LCOH}
While the comparison between different configurations via the $\opex$ offers interesting insights into the hydrogen production costs resulting from the scheduling optimization, it does not include component costs. In order to perform a comparison ceteris paribus, the Levelized Cost of Hydrogen ($\lcoh$) analysis is framed as a retrofit assessment, adopting a lifetime of 10 years and a discount rate of 6\% \cite{travaglini_towards_2026}. The $\smr$ unit is treated as an existing asset within the refinery, considering its investment cost as sunk, and therefore excluding it from the evaluation. Only the $\capex$ associated with the hydrogen storage system and the electrolytic hydrogen production assets, namely stacks and balance of plant, are accounted for as additional upfront investment.

\subsubsection{Carbon emissions}

The total operational carbon emissions of the system are estimated to enable a comparison between the reference $\smr$-only configuration and the hybrid $\smr$–electrolyzer solutions. 

Regarding the $\smr$ fuel supply, $CO_2$ emissions have been estimated assuming a factor of 2.7 kg per kg of natural gas, representing the typical direct emission associated with methane oxidation processes \cite{tu_delft_113_2024}. No distinction is made between natural gas and fuel gas streams potentially used within the refinery, and a single representative emission factor is applied for simplicity.

For grid electricity, as detailed in Section \ref{sec:Results_envir}, a range of carbon intensity values has been tested in order to deal with the uncertainty related to the power system developments.

\section{Case study: data \& assumptions} \label{sec:Case study}
The case study is an industrial refinery in Spain. The reference case consists of a hybrid hydrogen production system integrating an existing $\smr$ with a nominal hydrogen production capacity of 4 t/h, a modular 100 MW electrolyzer, on-site hydrogen storage, and wind-based renewable electricity supplied through PPA with a Wind-to-electrolyzer capacity ratio of 2:1.  A full year is considered, assuming an hourly resolution. Where applicable, all time series have been obtained for the year 2024. All other techno-economic assumptions made on the electricity market and plant components for the reference case are described below.

\subsection{Electricity market \& wind power}
Electricity purchased from the wholesale market is priced at the hourly day-ahead market price $\elcost$ cleared in the Iberian electricity market in 2024 \cite{omie_omie_2026}. In addition to the energy price, grid electricity is subject to a composite fee parameter $\gridFee$, which aggregates non-regulated supplier tariffs, regulated market and system operation fees, energy-based network access tolls, and electricity taxes. This parameter includes a non-regulated market tariff reflecting supplier margin and commercial services, OMIE market operation fees, REE system operation fees, and the regulated energy component of the ATR~6.4 network access tariff. Energy-related taxes, including the electricity generation tax and excise tax, are applied as proportional surcharges on volumetric electricity costs.

Wind power generation is represented through a time-dependent hourly capacity factor corresponding to a generic offshore site in Spain \cite{staffell_using_2016}. The dataset is derived from the MERRA reanalysis database \cite{rienecker_merra_2011}.  Electricity supplied under the wind PPA is remunerated at a fixed price $\ppaCost$, equal to 50€/MWh, and subject to a distinct composite fee parameter $\windFee$. This parameter includes regulated market and system operation fees, energy-based network access tolls, and applicable electricity taxes, while excluding non-regulated supplier margins, which are assumed not to apply to bilateral PPA contracts in this test case.
In addition to volumetric charges, a fixed power-based network access cost is applied through the ATR~6.4 power toll and calculated based on the contracted electrical capacity. This cost is independent of energy consumption and represents a fixed annual charge.

Table~\ref{tab:tariffs_spain} summarizes all electricity-related fees and parameters used.

\begin{table}[ht]
\centering
\caption{Electricity market tariffs and fees in Spain in 2024.}
\label{tab:tariffs_spain}
    \begin{tabular}{l c c}
        \toprule
        \textbf{Parameter} & \textbf{Unit} & \textbf{Value} \\
        \midrule
        Non-regulated market tariff (supplier fee) & EUR/MWh & 10.00 \\
        OMIE market operation fee & EUR/MWh & 0.04 \\
        REE system operation fee & EUR/MWh & 0.17 \\
        ATR~6.4 energy tariff & EUR/MWh & 1.551 \\
        ATR~6.4 power tariff & EUR/kW-year & 13.95 \\
        Electricity generation tax & \% & 7.0 \\
        Electricity excise tax & \% & 0.77 \\
        \bottomrule
    \end{tabular}
\end{table}

Finally, in order to quantify the carbon content of grid electricity, specific emission factors have been considered. In 2024, the Spanish system's average emission factor was 108 kg/MWh \cite{nowtricity_co2_2026-2}. To account for the uncertain long-run development of the electricity system, values of 0 and 300 kg/MWh have been tested \cite{ricks_short-run_2024}.

\subsection {Electrolyzer and Hydrogen Storage}
Table \ref{tab:EL_ST params} provides an overview of the reference parameter values considered for the electrolyzer modules and the hydrogen storage tank.

\begin{table}[ht]
    \centering
    \caption{Electrolyzer and hydrogen storage system model parameters}
    \label{tab:EL_ST params}
    \begin{tabular}{l r l c}
        \toprule
        \textbf{Parameter} & \textbf{Value} & \textbf{Unit} & \textbf{Reference} \\
        \midrule
        \multicolumn{4}{l}{\textbf{Electrolyzer}} \\
        \midrule
        $\Pmin$                     & 15                  & \%            & \cite{raheli_conic_2023} \\
        $\Psb$                      & 1                  & \%            & \cite{raheli_conic_2023} \\
        $\thsb$                     & 8                     & h             & \cite{lange_technical_2023} \\
        $\lagH$                     & 15                    & min           & \cite{wang_water_2024} \\
        $\lagO$                     & 1                     & h             & \cite{ding_experimental_2023} \\
        $\capex_{tot}$               & 1000-2000             & EUR/kW        & \cite{travaglini_offshore_2025, esmap_electrolyzers_2026} \\
        $\eta_{drop\_replacement}$  & 10                    & \%          & \cite{park_impact_2025} \\
        $\eta_{max}$                & 65                    & \%          & \cite{raheli_conic_2023} \\
        $\dop$                      & $1.3 \times 10^{-4}$  & $\%/h$      & \cite{park_impact_2025} \\
        $\dcold$                    & $1.09 \times 10^{-3}$ & $\%/event$  & \cite{park_impact_2025} \\
        \midrule
        \multicolumn{4}{l}{\textbf{Hydrogen Storage}} \\
        \midrule
        $\SOC[min]$         & 10                    & \%          & [-] \\
        $\SOC[0]$           & 50                    & \%          & [-] \\
        $\effstin$          & 95                    & \%          & \cite{singh_performance_2025} \\
        $\effstout$         & 100                   & \%          & \cite{singh_performance_2025} \\
        $\maxfin$           & 1000.0                & kg/h          & [-] \\
        $\maxfout$          & 2000.0                & kg/h          & [-] \\
        $\capex$             & 400                   & EUR/kg        & \cite{houchins_hydrogen_2022} \\

        \bottomrule
    \end{tabular}
\end{table}

The minimum and initial $\SOC{}$, have been chosen by the authors for safety and reliability reasons.  $\SOC[0]$ represents both the $\SOC{}$ of the pressure vessel at the beginning of the first optimization and at the end of each operational window (10 days). Therefore, while the model optimizes the scheduling in order to obtain a $\SOC{}$ of 50\% at the 10th day, the final tank level is the one calculated at the end of the week. This value is passed on to the next optimization problem as the initial SOC.

\subsection {SMR}
The operation of the $\smr$ requires two separate flows for the endothermic reforming reaction. Specifically, $\ngas$ is used as feedstock for hydrogen production, while the fuel gas is combusted in the reformer furnace to supply the process heat required for the reaction. Therefore, the overall efficiency of the $\smr$, which accounts for both the fuel streams, can be defined as the ratio between the hydrogen production rate and the total gas consumption, including feedstock and furnace fuel. The component is free to operate in its operational range, set between 40\% and 100\% of the nominal capacity, assuming a variable efficiency linearly dependent on the load. Industrial reformers are usually operated close to their design load, mainly because of the efficiency penalty at part load. Nevertheless, they are designed to operate at reduced rates: most reformers have a minimum turndown of 40--50\% of the design rate \cite{johnson_matthey_hazards_2020}. The minimum load of 40\% adopted here therefore lies within the technical range. The hourly load variations permitted by the ramp limit, instead, represent an optimistic estimate of the flexibility of an existing unit, as operators tend to avoid frequent load changes. The SMR schedules obtained should thus be interpreted as an upper bound on the benefits of flexible reformer operation. The choice to model the component with variable efficiency enables the optimized scheduling of the hybrid refinery, switching to electrolytic hydrogen when it becomes cheaper. 

The high thermal inertia and temperatures required for the reactions lead to a component ramp rate of 10\% per hour \cite{allam_transient_2025}, and start-up time of six hours \cite{schroders_energy_2018}, as summarized in Table \ref{tab:SMR params}.

\begin{table}[ht]
    \centering
    \caption{$\smr$ parameters}
    \label{tab:SMR params}
    \begin{tabular}{l r l c}
        \toprule
        Parameter & Value & Unit & Reference\\
        \midrule
        Full-load efficiency            & 0.3                   & kg$_{H_2}$/kg$_{NG}$              & \cite{szablowski_review_2025}\\
        Minimum-load efficiency         & 0.25                  & kg$_{H_2}$/kg$_{NG}$              & \cite{szablowski_review_2025}\\
        $\sizeSMRmin$                   & $0.4\cdot\sizeSMR$    & t                               & \cite{szablowski_review_2025}\\
        $\smrrr$                        & 10                    & \%/h                            & \cite{allam_transient_2025}\\
        $\smrsulag$                     & 6                     & h                               & \cite{schroders_energy_2018}\\
        $\smrqsb$                       & $0.05\cdot\smrngdes$  & t                               & \cite{schroders_energy_2018}\\
        \bottomrule
    \end{tabular}
\end{table}

The parameters for conversion efficiency, both at maximum and minimum load, are extrapolated from \cite{szablowski_review_2025}. $\ngas$ prices have been taken from the Spanish market database \cite{mibgas_mibgas_2026}.

\subsection{Sensitivity Analysis}
Building upon the reference set-up, the sensitivity analyses are structured along four main dimensions (Table \ref{tab:reference_case}):

\begin{table}[ht]
    \centering
    \caption{Reference case and sensitivity analysis parameters assumed for the hybrid refinery configuration.}
    \label{tab:reference_case}
    \begin{tabular}{lrrl}
        \toprule
        Parameter & Reference value & Sensitivity analysis & Unit\\
        \midrule
        $\size$                 & 100       & 60-120    & MW \\
        $\el$ configuration     & 5 × 20    & 1×100, 2×50, 5×20, 10×10& Modules × MW \\
        $\sizeST$               & 3         & 1-5   & t \\
        $\wth$                  & 4         & 0-4   & €/kg \\
        $\gth$                  & 2         & 0-2   & €/kg \\
        \bottomrule
    \end{tabular}
\end{table}

\begin{itemize}
    \item Electrolyzer nominal capacity: The installed capacity is varied from 60 MW to 120 MW in steps of 20 MW, while maintaining a constant wind-to-electrolyzer ratio. Since the module size is fixed, changing the total capacity also modifies the number of stacks.
    \item Electrolyzer modularization: At fixed nominal capacity (100 MW), the internal configuration is varied (1×100 MW, 2×50 MW, 5×20 MW, 10×10 MW) to assess the impact of stack-level flexibility and load distribution.
    \item Hydrogen storage capacity: Four configurations are considered: no storage, 1 t, 3 t, and 5 t, to evaluate the role of temporal decoupling between production and demand.
    \item Hydrogen premia scenarios: Policy- or market-driven revenue structures are varied to assess market sensitivity: No premia, Moderate support (1 €/kg low-carbon, 2 €/kg green), Strong support (2 €/kg low-carbon, 4 €/kg green);
\end{itemize}

This sensitivity analysis is conducted ceteris paribus, keeping all other parameters at their reference values.
\section{Results and Discussion} \label{sec:Results}
This Section compares the performance of the hybrid hydrogen production system (i.e., the electrolyzer, hydrogen storage, and the legacy SMR unit) to the current situation (i.e., the legacy SMR unit). For a consistent comparison, both configurations include the costs and revenues of the wind PPA (in the SMR-only case, all contracted wind electricity is sold on the day-ahead market), so that the reported differences reflect only the integration of electrolysis rather than the presence of the PPA contract. 

Our results illustrate that the hybrid configuration leads to a 23\% decrease in LCOH with respect to the SMR standalone plant (Section \ref{sec:Results_solo_SMR}). Section \ref{sec:results_scheduling} describes how the optimal scheduling approach to minimize degradation lies in the load distribution among individual electrolyzer modules. Finally, Sections \ref{sec:Results_sensitivity} and \ref{sec:Results_LCOH} show that the most influential parameters on plant operation and $\opex$ are the Electrolyzer capacity and hydrogen remuneration scheme.  

\subsection{Electrolytic hydrogen decreases system costs} \label{sec:Results_solo_SMR}

Assuming that the $\smr$ fully meets the refinery hydrogen demand for one representative year of operation, corresponding to about 35 kt of hydrogen, the total $\opex$ amounts to 64.6 M€, corresponding to a LCOH of 1.85 €/kg. Recall $\capex$ are neglected, but this cost does include the PPA and NG expenditures and the revenues related to the sales of available wind power.

Including the $\el$ electrolyzer in the existing refinery, partially displacing $\smr$-based hydrogen production, changes the economic and environmental performance. The $\smr$ contribution decreases to 71.5\%, while electrolytic hydrogen serves 28.5\% of the total demand, split into green (24.3\%) and low carbon (4.2\%) production. Accounting for the additional investments required and the change in OPEX (detailed below), the LCOH drops to 1.43 €/kg in our reference configuration. This corresponds to a 23\% reduction. Similarly, as detailed below, the introduction of electrolytic hydrogen contributes to decreasing the carbon footprint of the refinery of 95 kt with respect to the $\smr$ standalone case, corresponding to a 25\% reduction.

\begin{figure}[!ht]
    \centering
    \includegraphics[width=\textwidth]{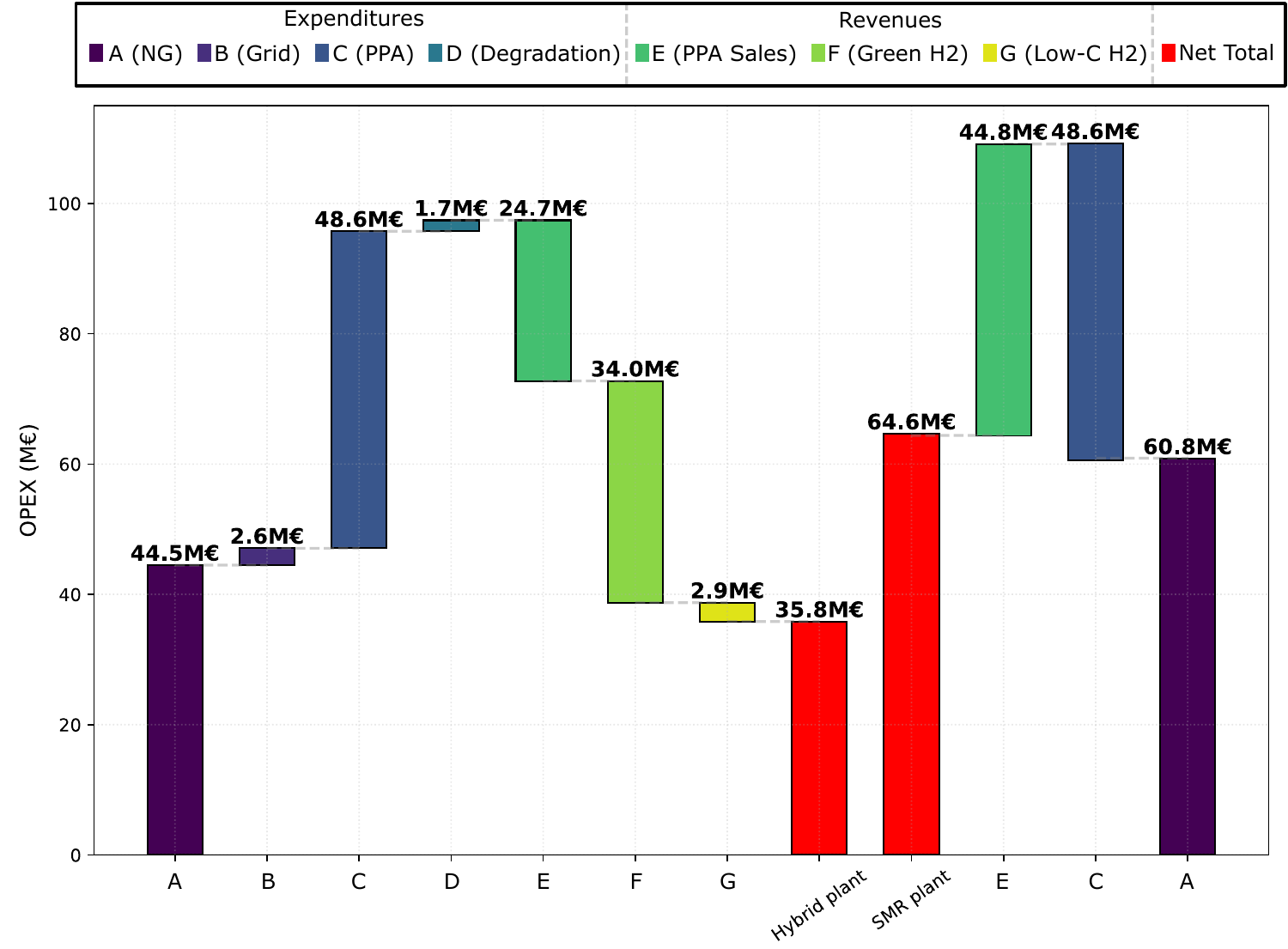}
    \caption{$\opex$ breakdown for the two plant configurations.}
    \label{fig:waterf_opex}
\end{figure}

Yearly $\opex$ decreases to about 35.8 M€, corresponding to a specific operational hydrogen cost of 1.02 €/kg. This decrease is primarily driven by the combined effect of (i) optimization of the combined procurement of electricity and natural gas and (ii) the additional revenue streams associated with certified renewable and low-carbon hydrogen, as depicted in Fig.\ref{fig:waterf_opex}. Total operational expenditures amount to 97.4 M€, and the revenues from green, low-carbon hydrogen and wind energy sales reach 34 M€, 2.9 M€, and 24.6 M€. 

To calculate the LCOH, one needs to capture the impact of electrolyzer degradation on its performance. The gradual decrease in hydrogen production capacity due to the reduction in stack efficiency ($d$), estimated at around 0.85\% per year, is compensated by the $\smr$'s progressive increase in hydrogen output in order to ensure full demand coverage. The electrolyzer conversion efficiency is estimated to decrease from 17.30 kg/MWh (average value during the first year of operation) to 15.97 kg/MWh (tenth year of operation). This results in higher NG consumption and, therefore, increased fuel-related costs over time. Assuming that the share of time in the ON state remains constant at 74\% over the considered time span, the associated electricity consumption is nearly constant on an annual basis. Consequently, electricity-related operating expenditures are assumed to be stable throughout the project lifetime. Accounting for these effects, the hybrid plant exhibits a total $\opex$ of approximately 364 M€, corresponding to a specific operational cost of 1.04 €/kg. 

\subsection{Hybrid hydrogen supply system scheduling} \label{sec:results_scheduling}
Zooming in on the operational scheduling of the hybrid hydrogen supply system shows that the SMR and hydrogen storage are critical for facilitating the electrolyzer's intermittent output and capturing low-priced electricity for hydrogen production.

\begin{figure}[!ht]
    \centering
    \includegraphics[width=\textwidth]{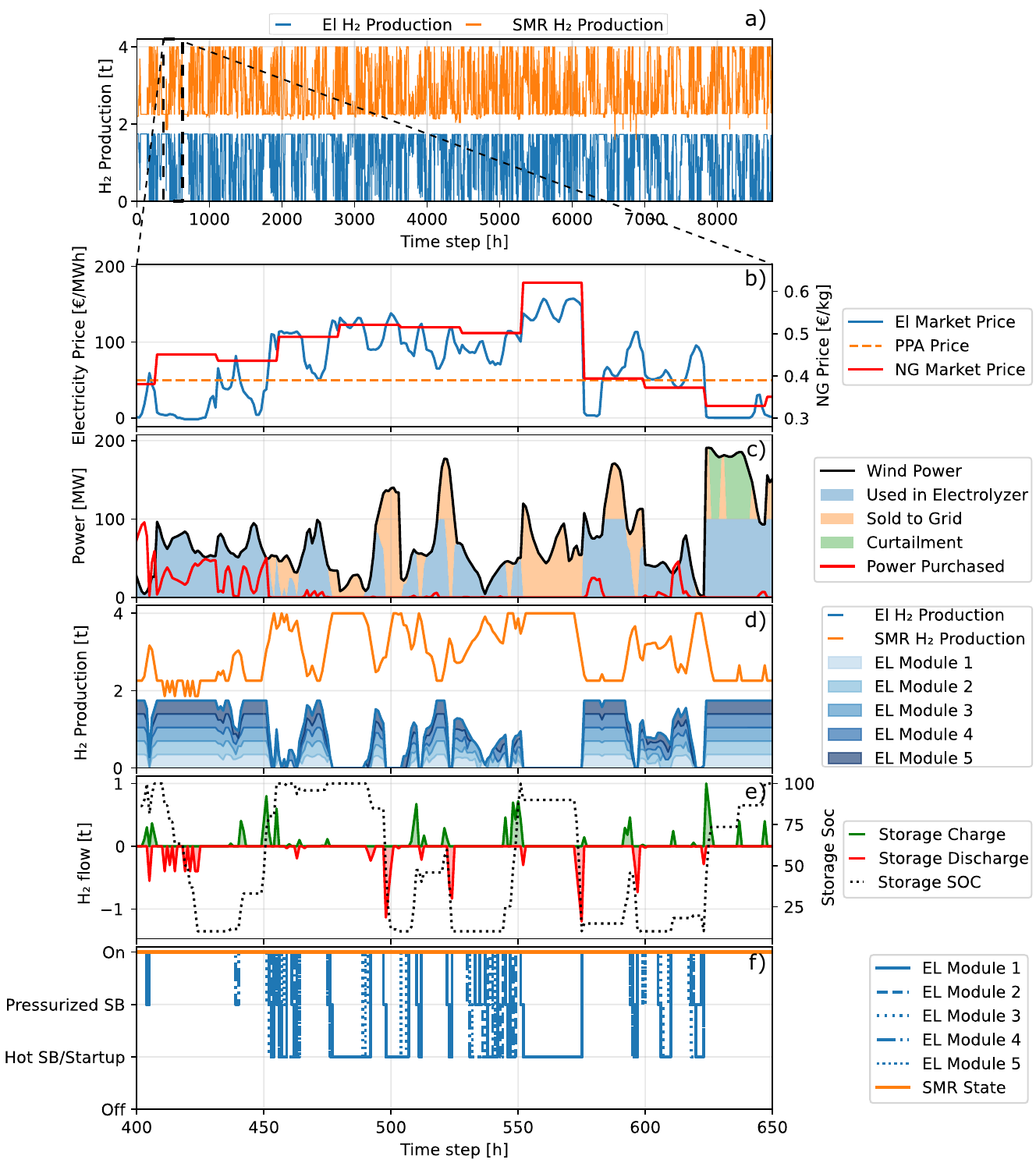}
    \caption{Optimal operational scheduling of the hydrogen plant. Figure (a) shows the yearly trend of hydrogen production, while figures (b–f) present a 250-h zoom: (b) energy prices, (c) wind power utilization and grid interactions, (d) hydrogen production by source, (e) hydrogen storage utilization, and (f) state transitions of the installed technologies.}
    \label{fig:td_plant}
\end{figure}

As illustrated in Fig.\ref{fig:td_plant} d), the $\smr$ load trajectory respects predefined ramp-rate limits, oscillating between 50\% and 100\% of its nominal production, and ensuring realistic transient behavior during load adjustments. Despite the technical minimum load being set at 40\%, the reduced efficiency in this operational point makes it economically ineffective and rarely explored (see Fig.\ref{fig:td_plant} a)). The $\smr$ never shuts down in the considered year. 

The integration of hydrogen storage is critical to the plant’s operational flexibility, as it allows decoupling of hydrogen production and demand. By storing hydrogen during periods of low electricity prices (or high renewable availability) and discharging it when hydrogen production is more expensive, the storage system enables the optimizer to leverage market volatility while ensuring a consistent supply to the end-user. However, hydrogen storage mainly acts as a buffer, allowing gradual variations in hydrogen production for both technologies. As shown in Fig.\ref{fig:td_plant} e), the tank's limited capacity results in frequent discharges to the minimum allowed SOC, set at 10\%, see time steps 440, 510, 540, and 600. Although storage capacity is limited, its main purpose is to smooth out transitions, satisfying demand despite the long ramp rates of the hydrogen production technologies.

Looking at the electrolyzer, Fig.\ref{fig:td_plant} a) highlights how the component explores its full operational range, including frequent transitions to pressurized and hot stand-by states Fig.\ref{fig:td_plant} f).
This figure also depicts the treatment of startup sequences and standby modes. This also illustrates how the model explicitly accounts for lag times associated with cold and warm starts, which temporarily delay hydrogen production and increase electricity consumption.

At the submodule level, the scheduling algorithm distributes load among individual electrolyzer modules to minimize degradation while maintaining overall hydrogen output. The contribution of each module is highlighted by the different blue shades in Fig.\ref{fig:td_plant} d). This internal coordination enables partial-load operation and rotational dispatch strategies, thereby equalizing stack wear without compromising plant-level demand satisfaction and reducing the impact of the minimum load threshold. With each module controlled individually, the effective minimum load threshold is 3MW (15\% of 20 MW) rather than 15 MW (15\% of 100 MW). 

A closer look at the wind power utilization in the selected portion of the year (Fig. \ref{fig:td_plant} c)) highlights how, over the entire year, 60\% of the available wind energy contracted under the PPA is converted into hydrogen, while 37\% is sold, and 3\% is curtailed. Curtailment occurs when the electrolyzer is working at nominal capacity, and the electricity market conditions make it unprofitable to sell the excess energy. Finally, electricity purchased from the grid represents only about 10\% of the total input to the electrolyzer. This is consistent with the results shown in Fig.\ref{fig:waterf_opex}, since it represents just a marginal portion of the total $\opex$.

\begin{figure}[!ht]
     \centering
     \includegraphics[width=0.7\textwidth]{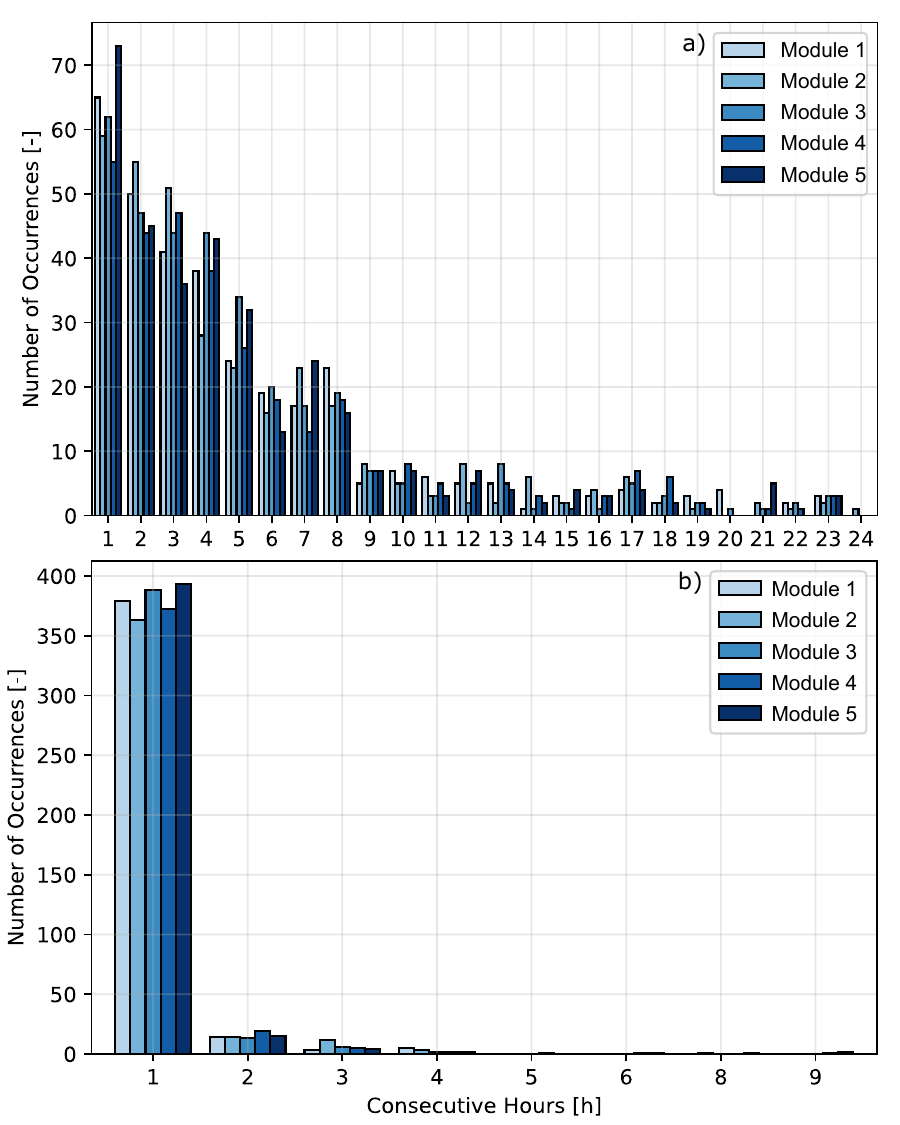}
     \caption{Number of consecutive hours in hot (a) or pressurized (b) stand-by for all electrolyzer modules.}
     \label{fig:ALK_sb}
\end{figure}

The electrolyzer modules spend 74\% of the year in the ON state, and their operating hours are distributed throughout the year. The remainder of the year, the modules are in the stand-by state: about 5\% and 21\% of the time in pressurized and hot standby. Additionally, the hot stand-by state duration is not constrained (see time steps 550-575 in Fig.\ref{fig:td_plant} f)), but for the boost every eight hours. Fig. \ref{fig:ALK_sb} a), in fact, shows that the units can experience up to 24 hours of hot standby. On the other hand, the consecutive residence time in pressurized stand-by rarely exceeds three hours (Fig.\ref{fig:ALK_sb} b)), consistently with operational guidance from the technology manufacturer, which discourages extended stay in this state.  This reflects the trade-off between electricity price signals, hydrogen premia, and degradation minimization. Standby states are preferred to OFF, which is always avoided in the optimized time span. Averaged over the year, differences among modules are less than 1 percentage point, illustrating quasi-homogeneous degradation of the stacks. Note, however, that during individual time steps, the modules are in different operating states, depending on market conditions (Fig.\ref{fig:td_plant} f)).

\subsection{Sensitivity analyses}\label{sec:Results_sensitivity}
In the following sensitivity analyses, a comparison among scenarios is performed on aggregated annual indicators, including total energy utilization, electrolytic and reformer-based hydrogen production, final stack degradation, and economic metrics. After an in-depth discussion of the sensitivity analyses performed, the impact on aggregate metrics such as the LCOH and environmental impact is provided.

\paragraph{Impact of Hydrogen premia on scheduling and costs}
Concerning hydrogen premia, three policy scenarios have been considered: (i) absence of premia for both low-carbon and green hydrogen, (ii) moderate support (1 €/kg for low-carbon and 2 €/kg for green hydrogen), and (iii) the reference case with strong support (2 €/kg for low-carbon and 4 €/kg for green hydrogen). 


As hydrogen support increases, the annual $\opex$ decreases from 61.3 M€ in the no-premium case to 52.1 M€ under moderate support, and further to 35.8 M€ in the strong-support scenario. This corresponds to a reduction of more than 25 M€ between the extreme cases, highlighting the strong influence of green and low-carbon hydrogen incentives.

The variation in $\opex$ is directly linked to a shift in hydrogen production pathways. In the absence of premia, the $\smr$ supplies the majority of hydrogen demand (31.16 out of 35 kt), while electrolytic hydrogen production is limited to 3.24 kt, corresponding to a capacity factor of 21\% (26\% of the time in the ON state). As premia increase, electrolyzer dispatch becomes progressively more attractive: green hydrogen production rises to 5.61 kt under moderate support (45\% of the time in the ON state) and to 8.51 kt in the strong-support scenario (74\% of the time ON). Correspondingly, $\smr$ production decreases to 28.49 kt and 25.09 kt. 

Without hydrogen premia, electrolyzer modules experience non-negligible OFF periods (approximately 8–16\% depending on the unit), corresponding to multiple cold start-up events (6–9 per unit over the optimization horizon). Under moderate support, OFF time drops significantly to around 1.5–2.8\%, and cold start-up events are reduced to 1–3 occurrences per unit. In the strongest support scenario, OFF periods are completely eliminated, and no cold start-up events are observed, indicating continuous operation of all modules throughout the year. Despite these differences in shutdown behavior, the final unit utilization remains nearly uniform across modules within each scenario. This confirms that the internal scheduling algorithm balances operational states among units to achieve symmetric degradation.

\begin{figure}[!ht]
    \centering
    \includegraphics[width=\textwidth]{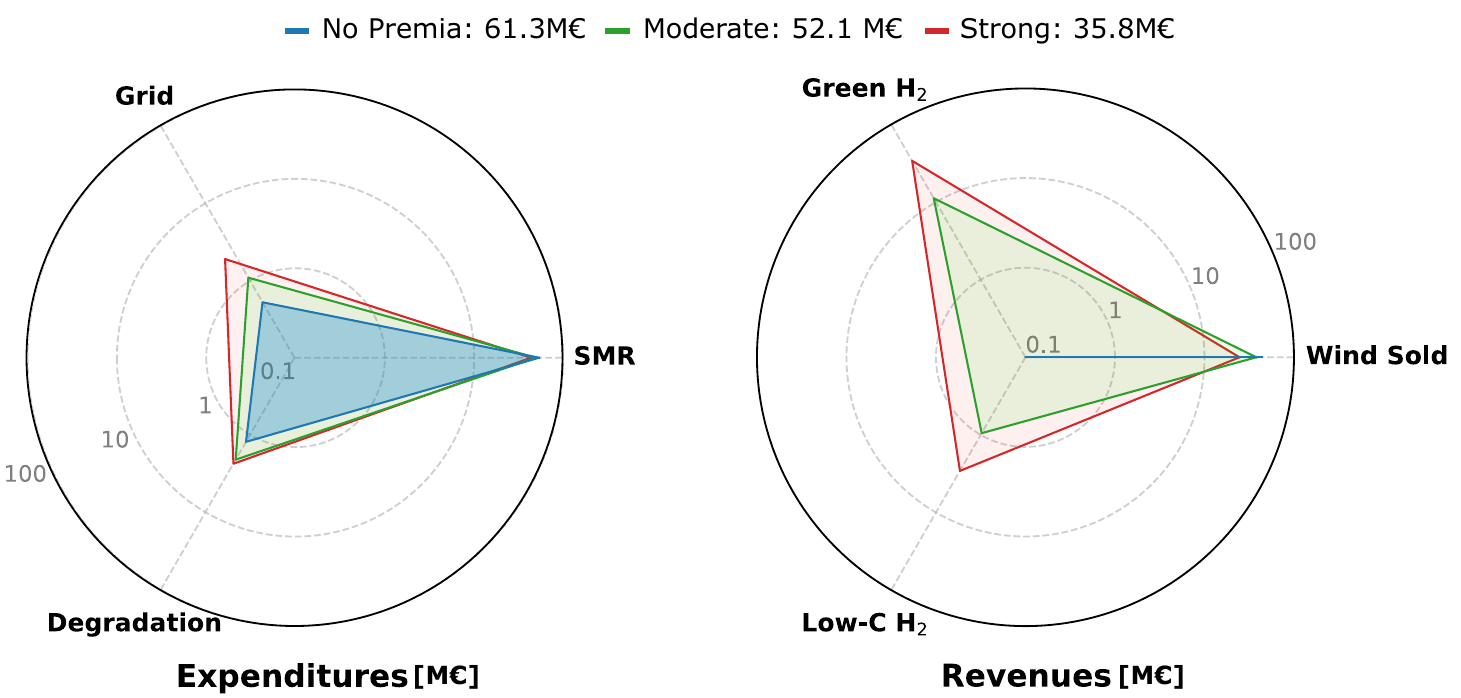}
    \caption{$\opex$ breakdown for the three remuneration schemes. Axes are reported on a logarithmic scale.}
    \label{fig:Radar_premia}
\end{figure}

Electricity directed to hydrogen production from wind increases from 186 GWh (no premia) to 481 GWh (high premia), while electricity sold to the grid decreases from 599 GWh to 304 GWh. In other words, higher hydrogen premia redirect renewable electricity from market sales toward internal hydrogen production. Although revenues from electricity sales decrease significantly (43.9 M€ to 24.7 M€), this reduction is more than compensated for by hydrogen-related revenues (Fig\ref{fig:Radar_premia}). Green hydrogen revenues increase from zero to 34.0 M€, and low-carbon hydrogen revenues reach 2.9 M€ in the strongest support scenario.

Natural gas costs decrease consistently with declining $\smr$ operation (54.8 M€ to 44.5 M€), further contributing to overall cost reduction. Grid electricity costs increase in the high-premium case due to intensified electrolyzer utilization, yet their contribution remains limited compared to the revenue gains from hydrogen incentives.

The different remuneration schemes also affect the LCOH. This cost metric exhibits a decrease from 2.17 €/kg to 1.9 €/kg to 1.43 €/kg when switching from no premia to the case with the strongest support.

Hydrogen premia act by shifting the merit order between the production routes. Each kilogram of electrolytic hydrogen displaces SMR production at its marginal cost ($c^{SMR}_t$), which ranges over the year between 1.13 and 2.45 €/kg. Since the PPA is remunerated on the whole contracted volume, the cost of using wind electricity for electrolysis is the revenue forgone by not selling it on the day-ahead market, $\lambda^E_t$. Wind-based electrolysis is therefore preferable to SMR production whenever $\lambda^E_t < \eta_t^{ALK}(c^{SMR}_t + \Pi^{H\_wind})$, where the average conversion efficiency of the electrolyzer is 17.3 kg/MWh. Similarly, grid-based electrolysis is preferable whenever $\lambda^E_t < \eta_t^{ALK}(c^{SMR}_t + \Pi^{H\_grid})$. In the absence of premia, these break-even prices average 29.6 and 17.9 €/MWh for wind- and grid-based production, and electrolysis is economically attractive in 28\% of the hours, in line with the 26\% of time the electrolyzer spends in the ON state. Moderate support raises the break-even prices to  64.2 and 35.2 €/MWh, and the share of attractive hours to 49\% (45\% ON), while strong support raises them to 98.8 and 52.5 €/MWh, and the share of attractive hours to 75\% (74\% ON). Premia therefore determine how many hours are economically attractive for electrolysis, and hence its utilization and the LCOH, whereas technical parameters such as storage size or module granularity only affect operation within those hours. The small differences between attractive hours and ON time, within 4\%, result from inter-temporal effects neglected in this static comparison, such as restart lags, standby costs, ramp limits, and storage availability, which make some isolated attractive hours not worth exploiting.

\paragraph{Impact of electrolyzer capacity on scheduling and costs}
The nominal electrolyzer capacity has been varied from 60 MW to 120 MW in increments of 20 MW, while maintaining fixed refinery hydrogen demand, sub-module sizes, and boundary conditions. 
Since the module size is kept constant across cases, reducing the overall installed capacity translates into a reduction in the number of independent modules. 
The ratio between nominal wind power availability and electrolyzer capacity has been maintained constant and equal to 2 for all configurations. This allows isolating the effect of electrolyzer sizing.


Increasing the electrolyzer nominal capacity results in a systematic reduction in annual operating expenditure. Specifically, each 20 MW increment in installed capacity leads to a quasi-linear decrease of approximately 5 M€ in yearly $\opex$, demonstrating the economic advantage of electrolytic hydrogen integration under the assumed premium structure. This is the compound result of multiple factors. NG costs decrease monotonically from 51.1 M€ to 41.3 M€, with their share in total costs dropping from 61.7\% to 39.4\%. This reflects the progressive displacement of $\smr$-based hydrogen production as electrolyzer capacity increases. PPA-related electricity costs rise from 29.2 M€ to 58.4 M€, both in absolute terms and as a fraction of total costs (35.3\% to 55.7\%). Finally, degradation costs increase moderately with installed capacity (0.9 M€ to 2.0 M€), consistent with a higher component price. However, their contribution to total costs remains limited and constant(below 2\%), consistent with the almost constant component utilization.
On the revenue side, all streams scale proportionally with electrolyzer capacity. Revenues from green hydrogen increase from 20.2 M€ to 40.8 M€, maintaining a stable contribution of approximately 55\% of total revenues. Electricity sales revenues also increase (14.9 M€ to 29.7 M€), while their relative share remains nearly constant at around 40\%. Low-carbon hydrogen revenues show a smaller but proportional increase, remaining close to 5\% of total revenues across all configurations.

\paragraph{Impact of module capacity on scheduling and costs}
In order to isolate the effect of the module size on the flexibility and load distribution, four configurations have been analysed: a single 100 MW unit (1×100), two 50 MW modules (2×50), five 20 MW modules (5×20), and ten 10 MW modules (10×10).

Increasing modularization enhances internal operational flexibility. In contrast to the other configurations, the 10-module configuration allows lowering operational costs via the selective shutdown of individual units during the optimization horizon. An overall total of 13 shutdown events is observed; however, these are not uniformly distributed among modules. One unit is shut down three times, three units twice, four units once, and two units are never shut down. Despite this heterogeneous distribution of shutdown events, the difference in efficiency loss due to degradation levels across modules is within 0.8 percentage points at the end of the optimization period. This indicates that the internal scheduling strategy actively rotates operating states among units, balancing residence time in production, standby, and shutdown conditions to achieve symmetric wear. Such behavior is consistent with the trends observed above, where the optimizer systematically exploits internal flexibility to minimize uneven degradation while satisfying hydrogen demand and operational constraints. The balanced degradation does not result from an explicit balancing objective. The balancing mechanism lies instead in the efficiency correction of Eq. \ref{eq: hprod}: a less degraded module produces more hydrogen per unit of power, so whenever not all modules are required, the optimizer preferentially dispatches the least degraded ones. Over time, this rotates operating hours toward the least-aged units and progressively equalizes their degradation. 


From an energy perspective, electrolytic hydrogen production remains nearly unchanged across configurations (9.9 kt/y), confirming that modularization does not significantly affect aggregate output under fixed nominal capacity. Operational costs differ by at most 0.07 M€ across cases. Smaller module sizes allow producing more hydrogen from wind energy procured under the PPA, lowering the expenses for natural gas and revenues from the sale of electricity. 

\paragraph{Impact of storage capacity on scheduling and costs}
The impact of hydrogen storage capacity has been investigated by comparing four configurations: no storage, 1 t, 3 t, and 5 t of hydrogen storage. 
The impact of hydrogen storage capacity on system performance is primarily reflected in operational flexibility and cost buildup structure. As expected, decreasing the storage volume leads to a progressive increase in annual $\opex$. With limited or no buffering capability, hydrogen demand must be satisfied more strictly on a timestep-by-timestep basis, reducing the system’s ability to temporally decouple production from consumption.

This behavior is particularly evident in electrolyzer utilization. In the absence of storage, the electrolyzer operates approximately 5\% more time in the "ON" state compared to the configurations with 1 t, 3 t, and 5 t of storage. Conversely, for storage capacities equal to or greater than 1 t, the distribution among operating states remains nearly unchanged, indicating that even limited buffering is sufficient to preserve scheduling flexibility. 
Reducing storage capacity increases the share of green hydrogen production, rising from approximately 8.52 kt in the 5 t configuration to 8.58 kt in the no-storage case. Without storage, the electrolyzer cannot strategically shift operation toward lower-price periods; instead, it must operate whenever demand requires, purchasing electricity at the instantaneous market price. This reduces the opportunity for price arbitrage and leads to higher power procurement costs, but also increases revenues associated with green hydrogen premia. The increased operating hours intensify stack utilization, slightly raising degradation-related expenditures.

\subsection{Impact on the LCOH across the different sensitivity analyses} \label{sec:Results_LCOH}
\begin{figure}[!ht]
    \centering
    \includegraphics[width=\textwidth]{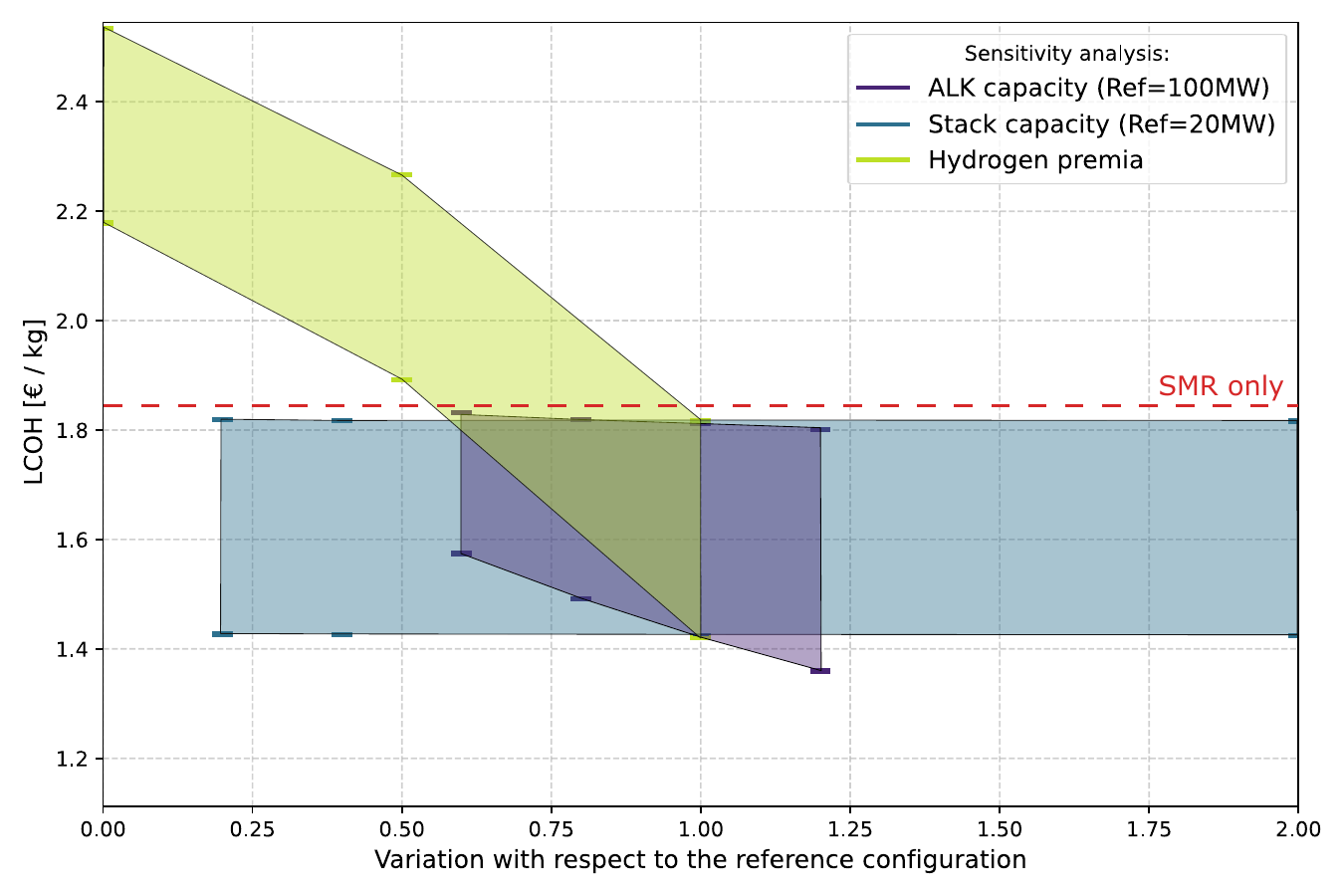}
    \caption{Impact of the electrolyzer (purple), stack (teal), and hydrogen premia (lime) on the LCOH. The range indicates the impact of the assumptions on the CAPEX of the electrolyzer (lower bound: 1000 €/kW, upper bound: 2000 €/kW).}
    \label{fig:LCOH}
\end{figure}

To provide a comprehensive economic comparison across the tested configurations, the impact of the main design and market parameters on the LCOH is summarized in Fig. \ref{fig:LCOH}. 
Considering the uncertainty in large-scale electrolyzer prices, two $\capex$ values have been considered as specified in Table \ref{tab:EL_ST params} to provide a range of possible outcomes. Specifically, the lower bound of the coloured areas in Fig.\ref{fig:LCOH} corresponds to a specific price per unit of capacity of 1000 €/kW, while the upper bound to 2000 €/kW.

As a reference point, the LCOH corresponding to the standalone $\smr$ configuration (1.85 €/kg) is identified, as shown by the red horizontal line in Fig.\ref{fig:LCOH}).  Variations in hydrogen storage capacity and stack modularity have only a limited influence on the resulting LCOH, as changes in OPEX are limited (see above) and CAPEX are assumed to be unaffected. These cases are hence combined in Fig. \ref{fig:LCOH}. The LCOH ranges from 1.43 €/kg to 1.82 €/kg due to different CAPEX assumptions.

Reducing the installed electrolyzer capacity lowers the associated $\capex$, but leads to higher operating costs as the system relies more heavily on $\smr$-based hydrogen production, progressively approaching the economics of the $\smr$-only LCOH.

In the absence of incentives or premia for electrolytic hydrogen, the hybrid configuration still achieves slightly lower $\opex$ than the $\smr$-only case due to partial renewable hydrogen production. However, once the additional $\capex$ is included, this scenario becomes the most expensive. The LCOH ranges from 2.17 to 2.59 €/kg. 

\subsection{Impact on carbon emissions across the different sensitivity analyses} \label{sec:Results_envir}
\begin{figure}[!ht]
    \centering
    \includegraphics[width=\textwidth]{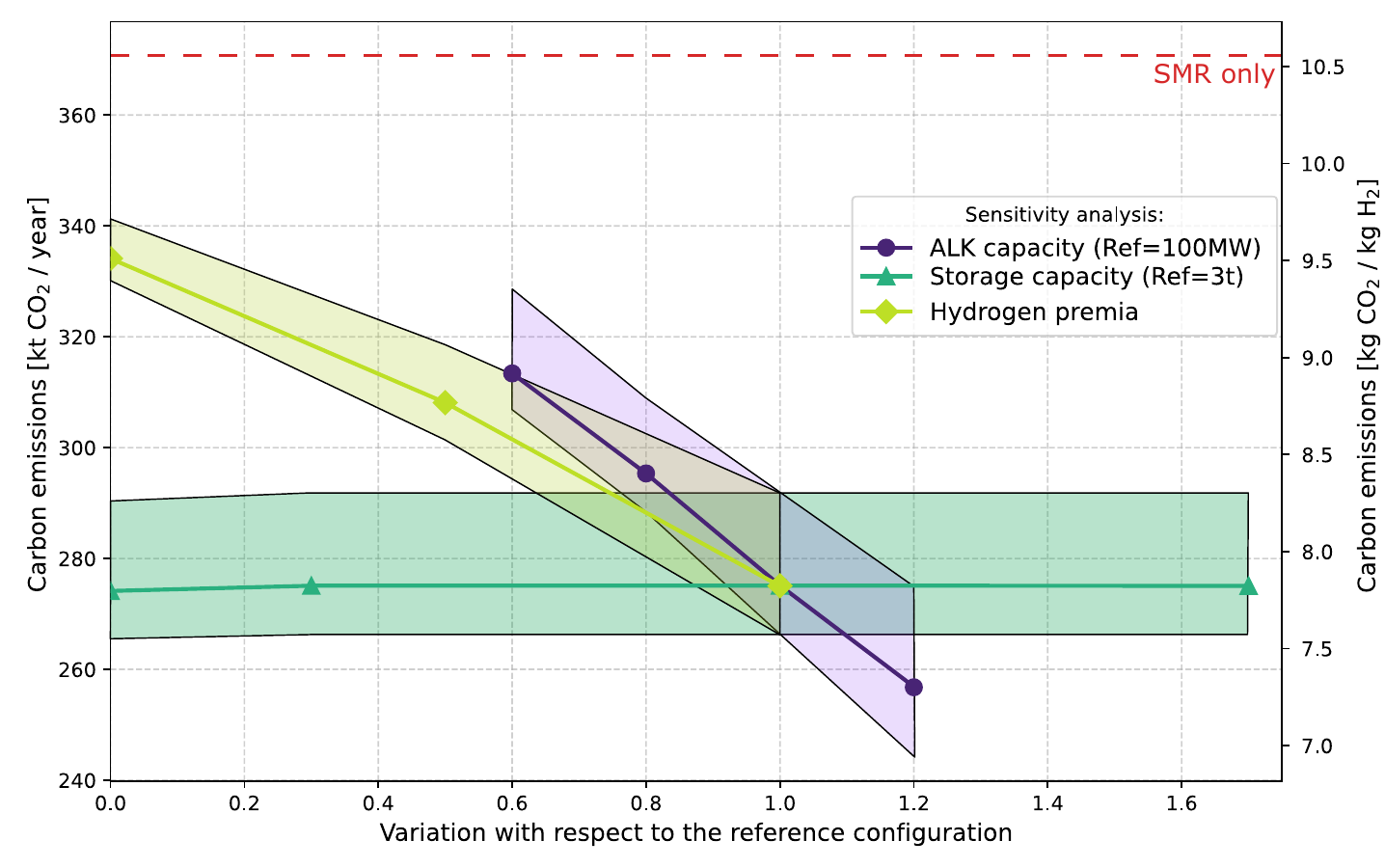}
    \caption{Impact of the electrolyzer size (purple), storage capacity (emerald), and hydrogen premia (lime) on the  CO$_2$ emissions associated with hydrogen production. The  range represents the impact of different assumptions on the carbon intensity for electricity (0 to 300 gCO2eq/kWh).}
    \label{fig:Carbon_EM}
\end{figure}

The analysis presented in this work does not aim to provide a complete life-cycle environmental evaluation. Instead, it aims to give an indicative estimation of the potential environmental benefits associated with the proposed hybrid configuration. Additionally, the quantification of electricity-related emissions is currently debated in the literature, particularly when short-run marginal emission rates are adopted to estimate the environmental impact of projects \cite{ricks_short-run_2024}. To account for uncertainty in electricity carbon intensity in this simplified assessment, the results are presented as a range of potential outcomes based on different emission factors. The results indicated by markers in Fig.\ref{fig:Carbon_EM} correspond to those obtained assuming the average carbon intensity of Spanish electricity in 2024 (108 kg/MWh \cite{nowtricity_co2_2026-2}), while the lower and upper bounds assume emission factors of 0 and 300 kg/MWh. This range provides a more robust indication of the potential emission reductions, and highlights which is the impact of electricity on the overall carbon footprint.

Results indicate that, beyond economic performance, adopting a hybrid configuration systematically reduces carbon emissions. This trend is observed across all tested scenarios, independently of electrolyzer capacity, storage size, hydrogen remuneration scheme, and the range of carbon intensity for electricity. 

For the reference configuration, the hybrid plant results in yearly emissions of approximately 275 kt of $CO_2$, compared to about 370 kt of the standalone $\smr$ case, corresponding to a 25\% reduction. In scenarios characterized by reduced economic incentives for electrolytic hydrogen production, the electrolyzer is dispatched less frequently, resulting in increased reliance on $\smr$-based hydrogen and the highest emissions observed in the sensitivities (see the lime marker in Fig.\ref{fig:Carbon_EM}). Under these conditions, carbon emissions increase up to approximately 334 kt per year. A similar effect is observed when the installed electrolyzer capacity is reduced, leading to emissions up to 328 kt$CO_2$ per year. Variations in stack and storage capacities show a minor impact on the overall plant emissions.

These trends are primarily explained by the linear relationship between emissions and energy inputs, combined with the relatively low carbon intensity of the Spanish electricity mix. The integration of renewable-based hydrogen production effectively displaces natural gas consumption, which represents the dominant source of emissions. Consequently, even when grid electricity is partially used to supply the electrolyzer, the overall carbon footprint remains lower than in the $\smr$-only configuration under the assumed emission factor.

The uncertainty on CO$_2$ emissions increases when moving from the $\smr$-only configuration towards the reference hybrid configuration. This effect arises from the progressively larger contribution of electricity purchased from the grid. A similar trend is observed in the sensitivity analyses on both hydrogen premia and electrolyzer capacity, where configurations with higher electrolytic hydrogen production exhibit a wider range of potential emission outcomes. Despite this variability, natural gas consumption remains the dominant driver of total emissions, as reflected by the relatively high lower bound of the estimated emission range. 

The sensitivity analyses on electrolyzer modularity and hydrogen storage capacity reveal only minor variations in total emissions with respect to the reference configuration. This is consistent with the relatively small changes observed in overall energy fluxes across these scenarios. While modularity and storage improve operational flexibility and economic performance, their influence on aggregate fuel and electricity consumption remains limited, leading to modest differences in the associated carbon footprint.
\section{Conclusions} \label{sec:Conclusions}
This study presents a techno-economic and operational assessment of a hybrid hydrogen production system integrating a legacy steam-methane reformer, a hydrogen storage, and an electrolyzer. The proposed framework explicitly captures plant-level scheduling and internal electrolyzer submodule dispatch while accounting for degradation dynamics and market-driven operations. The results provide insights into the economic, operational, and environmental implications of integrating renewable hydrogen production within an existing refinery infrastructure.

The main findings of the study can be summarized as follows:

\begin{itemize}
    \item Hybrid hydrogen production reduces operational costs compared to the SMR-only configuration up to 45\%, contingent on the green and low-carbon hydrogen premia. The integration of the electrolyzer, combined with hydrogen remuneration schemes, leads to a substantial reduction in operating expenditures by partially replacing natural gas-based hydrogen with electrolytic hydrogen production.

    \item Internal electrolyzer scheduling plays a key role in unlocking the flexibility in the hydrogen production system. Results show that a cumulative uniform load distribution among individual stacks is optimal to balance operating hours and standby states, achieving nearly even degradation across modules. This dispatch strategy allows the system to minimize asymmetric wear while maintaining hydrogen supply and exploiting favorable electricity market conditions.

    \item Hydrogen premia represent the most influential parameter for plant operation and economics. Policy- or market-driven remuneration mechanisms significantly alter the optimal dispatch of the hybrid plant, leading to LCOH variations of up to 51\%. Hydrogen premia fundamentally reshape the production mix by incentivizing renewable hydrogen generation and reducing SMR reliance.

    \item The hybrid configuration consistently reduces operational $CO_2$ emissions. Depending on the assumed carbon intensity of the electricity mix and the design of the hydrogen production plant, the $CO_2$ footprint of the produced hydrogen decreases by 10 to 34\%.
\end{itemize}

\paragraph{Limitations} The results should be interpreted within the boundaries of the adopted assumptions. First, the analysis relies on Iberian market prices, Spanish network tariffs, and an offshore wind profile for a single year (2024). Electricity prices, the gas-to-power price ratio, and wind resource quality are regionally dependent, so absolute cost results are not directly transferable, although the methodology is. Second, the model assumes perfect foresight; real operation under forecast uncertainty would yield higher costs. Third, the environmental assessment covers direct operational emissions only, and a full life-cycle assessment, including upstream methane emissions and electrolyzer manufacturing, is outside the scope of this work. Finally, degradation is represented linearly through operating hours and cold starts, and SMR start-up aging and ramping fuel penalties are neglected; their effect is limited in the analyzed scenarios, where the SMR never shuts down.

The findings presented herein are particularly relevant to refinery operators, as well as to energy system planners and policymakers seeking cost-effective, operationally reliable pathways for the gradual decarbonization of industrial hydrogen supply.

Future research will extend this framework by studying the influence of key design parameters, including electrolyzer technology, conversion efficiency, storage sizing, and wind power availability, at a broader energy system scale. This will provide insights into the optimal technology selection and system configuration for large-scale hydrogen production in industry. Further effort can be spent on the analysis of water procurement strategies to satisfy the needs of the electrolyzer, which may prove challenging in water-scarce areas, such as Spain.

\section*{Acknowledgments}
This publication is part of the WinHy project (file number KICH2.V4P.DUI21.006) within the ECCM research program, which is funded by the Dutch Research Council (NWO) under grant no. 16663 and by Repsol S.A.

\section*{Data availability}
The data/code is available in the following public GitHub repository: 

https://github.com/RTrava/HyOpt.git.

\bibliography{references}

\end{document}